\documentclass[
    aps,
    pra,
    twocolumn,
    floats,
    showpacs,
    superscriptaddress,
    nofootinbib,
    longbibliography
]{revtex4-1}

\usepackage{graphicx}
\usepackage{epsfig}
\usepackage{graphics}
\usepackage{times}

\usepackage{amsmath}
\usepackage{amssymb}
\usepackage{amsfonts}
\usepackage{mathtools}
\usepackage{bm}
\usepackage{bbm}
\usepackage{bbold}
\usepackage{euscript}
\usepackage{braket}
\usepackage{physics}
\usepackage{slashed}
\usepackage{dcolumn}

\usepackage{float}
\usepackage{wrapfig}
\usepackage[caption=false]{subfig}
\usepackage[export]{adjustbox}
\usepackage{booktabs}
\usepackage{tcolorbox}

\usepackage{tikz}
\usetikzlibrary{through,calc,positioning}
\usepackage{tkz-euclide}

\usepackage{rotate}
\usepackage{xcolor}
\usepackage[title,titletoc,toc]{appendix}
\usepackage[mathlines]{lineno}

\usepackage[
    pagebackref=false,
    colorlinks,
    linkcolor=magenta,
    citecolor=blue,
    urlcolor=magenta
]{hyperref}

\newcommand{\be}{\begin{equation}}
\newcommand{\ee}{\end{equation}}
\newcommand{\bea}{\begin{eqnarray}}
\newcommand{\eea}{\end{eqnarray}}

\newcommand{\bmt}{\left[\begin{matrix}}
\newcommand{\emt}{\end{matrix}\right]}

\begin{document}

\title{A minimal symmetry-faithful tight-binding model of silicon valleys for spin-qubit physics}

\author{S. A. Jafari}
\email{akbar.jafari@rwth-aachen.de}
\affiliation{2nd Institute of Physics C, RWTH Aachen University, 52074 Aachen, Germany}
\author{Hendrik J. Bluhm}
\email{bluhm@physik.rwth-aachen.de}
\affiliation{2nd Institute of Physics C, RWTH Aachen University, 52074 Aachen, Germany}

\date{\today}

\begin{abstract}
Silicon conduction-band valley physics is central to semiconductor quantum technologies, particularly spin qubits, for which valley splitting 
and its sensitivity to external perturbations are critical. Here, we introduce a minimal, symmetry-complete, four-parameter, two-orbital 
real-space tight-binding model for silicon valleys in terms of two effective orbitals, $\ket{a}$ and $\ket{c}$ residing on the two
(\textit{a}nion and \textit{c}ation) FCC sublattices of an 
effective silicon lattice. Constructed from local orbital components transforming according to the $\Delta_1$ and $\Delta_{2'}$ representations, 
these effective orbitals ensure that a Taylor expansion of the local two-band Hamiltonian around the $X$ point reproduces all symmetry-allowed terms 
of the corresponding $k\cdot p$ Hamiltonian.
Despite its simplicity, the model faithfully captures the electronic dispersion along the entire $\Gamma-X$ direction, closely reproducing the 
$20$-band $sp^3d^5s^*$ model of Niquet \textit{et al.}, with an RMS deviation below $56$ meV. This accuracy can be systematically improved, 
if needed, by incorporating additional hopping parameters. The model directly relates the offset $k_1$ of the conduction-band minima from $X$ point 
to the diagonal inter-sublattice hopping $t_d$ between the local orbitals on the $a$ and $c$ sites. It also captures the anisotropic effective masses 
and eliminates the spurious minimum at the $\Gamma$ point through a Wilson-like mass term.

Furthermore, we establish a systematic procedure for mapping strain-induced effects onto the four tight-binding parameters, where 
the relevant deformation potentials are first determined in the $k\cdot p$ limit using more elaborate reference models and are then matched to the 
corresponding small-momentum expansions of our local theory around the $X$ point. We demonstrate this procedure by mapping the effects of shear strain 
onto the hopping parameters of the real-space model. The same framework can be extended to other background fields, thereby enabling predictive 
modeling of externally controlled valley physics. 
By reducing the orbital basis from $20$ orbitals to just two, our model enables microscopic simulations of substantially larger silicon devices, 
facilitating the study of spatially nonuniform effects relevant to the modeling and design of silicon-based spin qubits. Furthermore, the model combines a Dirac-like band structure at the $X$ point with an underlying Ising-like degree of freedom encoded in the $\ket{a}$ and $\ket{c}$ orbitals, thereby providing a platform for probing Ising--fermion coupling using spin qubits.
\end{abstract}

\maketitle


\section{Introduction}
\begin{figure}[t]
    \centering
    \includegraphics[width=1.0\linewidth]{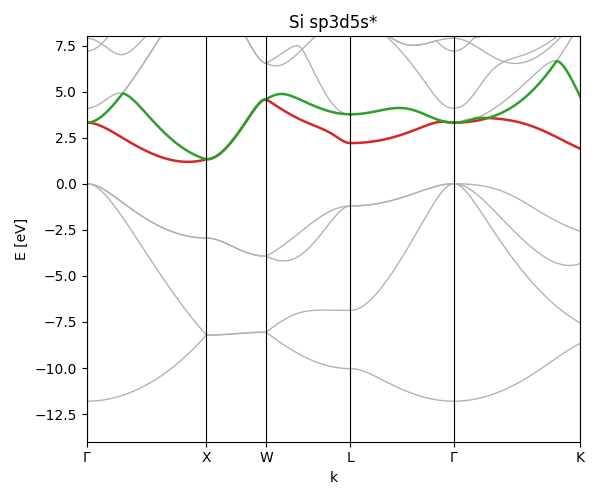}
    \caption{Tight-binding band structure of Si within the $sp^3d^5s^*$ parametrization of Niquet \textit{et al.}~\cite{Niquet2009}. 
    Bands 5 (red) and 6 (green) give rise to the silicon conduction-band valleys. Owing to the nonsymmorphic symmetry of the crystal, 
    these bands remain doubly degenerate along the entire $XW$ line, including at the $X$ point. This 
    topological nodal line degeneracy is preserved by 
    any approximation respecting the nonsymmorphic symmetry of silicon~\cite{Shtyk2020}. Upon departing from $X$ towards $\Gamma$, 
    the degeneracy is lifted, and the bands transform according to the $\Delta_1$ and $\Delta_{2'}$ representations~\cite{YuCardona2010}.}
    \label{fig:SiBands}
\end{figure}

Silicon exhibits six conduction-band minima, displaced from the $X$ points of the Brillouin zone by $\pm k_1$, where 
$k_1\approx 0.15\times 2\pi/a$ as in Fig.~\ref{fig:SiBands}~\cite{YuCardona2010}. 
These minima form three {\em pairs} along the $k_x$, $k_y$, and $k_z$ directions. Each pair constitutes a doublet whose two members $X_1^\pm$ transform 
into one another under the non-symmorphic space-group symmetries at the $X$ point~\cite{Jones1960BZ}. In this respect, the valley doublet 
is analogous to the familiar spin doublet formed by $\ket{\uparrow}$ and $\ket{\downarrow}$; however, the two doublets obey fundamentally 
different transformation laws, reflecting their distinct symmetry origins~\cite{Jafari2026}. 
This can account for valley-orbit mixing~\cite{Cvitkovich2026} in analogy to spin-orbit coupling, as well as spin-orbi-valley mixing~\cite{Steinschuld-SOV}. 
In Si/SiGe heterostructures, uniaxial strain lifts the degeneracy of two of these pairs, leaving the remaining two pairs to form a 
four-dimensional spin-valley space relevant to spin-qubit operation~\cite{Burkard2023}. The degeneracy of these valleys and its sensitivity 
to external perturbations~\cite{Thayil2025,Friesen2006} constitute major challenges for the scalability and reliable operation of silicon spin qubits~\cite{Losert2023,Woods2024}.

Within the band picture, the valley is fundamentally a $\mathbf{k}$-space property defined in the Brillouin zone. However, the phenomenology of 
valley splitting and valley-dependent $g$-factors, as revealed by shuttling experiments, appears to point towards a more local character of the 
valley degree of freedom~\cite{Volmer2024,Volmer2026}. This observation motivates two complementary goals: conceptually, to clarify how 
a $\mathbf{k}$-space degree of freedom can be represented in terms of real-space entities; and practically, to develop a simple yet quantitatively 
reliable real-space framework for calculating valley-dependent properties in the presence of spatially varying background perturbations.
An effective microscopic model should describe the longitudinal ($z$) dynamics, 
preserve the relevant crystal symmetries, and provide a predictive framework for incorporating strain and other 
external perturbations. 
The present work addresses these goals by showing that the action of the glide operation on the $\mathbf{k}$-space {\em valleyor} states $\ket{X_1^\pm}$ 
can be reproduced in real space by constructing two effective local degrees of freedom, $\ket{a}$ and $\ket{c}$, as eigenstates of the glide operator. 
The glide symmetry constrains these states to reside on the anion and cation (FCC) sublattices, respectively, of an effective silicon lattice.

The incommensurate displacement $\pm k_1$ of the valley minima from the $X$ points might appear to pose a challenge to constructing a \textit{minimal} 
short-ranged real-space model. We overcome this difficulty by associating the valley displacement with an effective internal degree of freedom whose 
magnitude is directly controlled by an inter-sublattice hopping parameter $t_d$ between the $\ket{a}$ and $\ket{c}$ orbitals. 

\begin{figure}[t]
    \centering
    \includegraphics[width=0.8\linewidth]{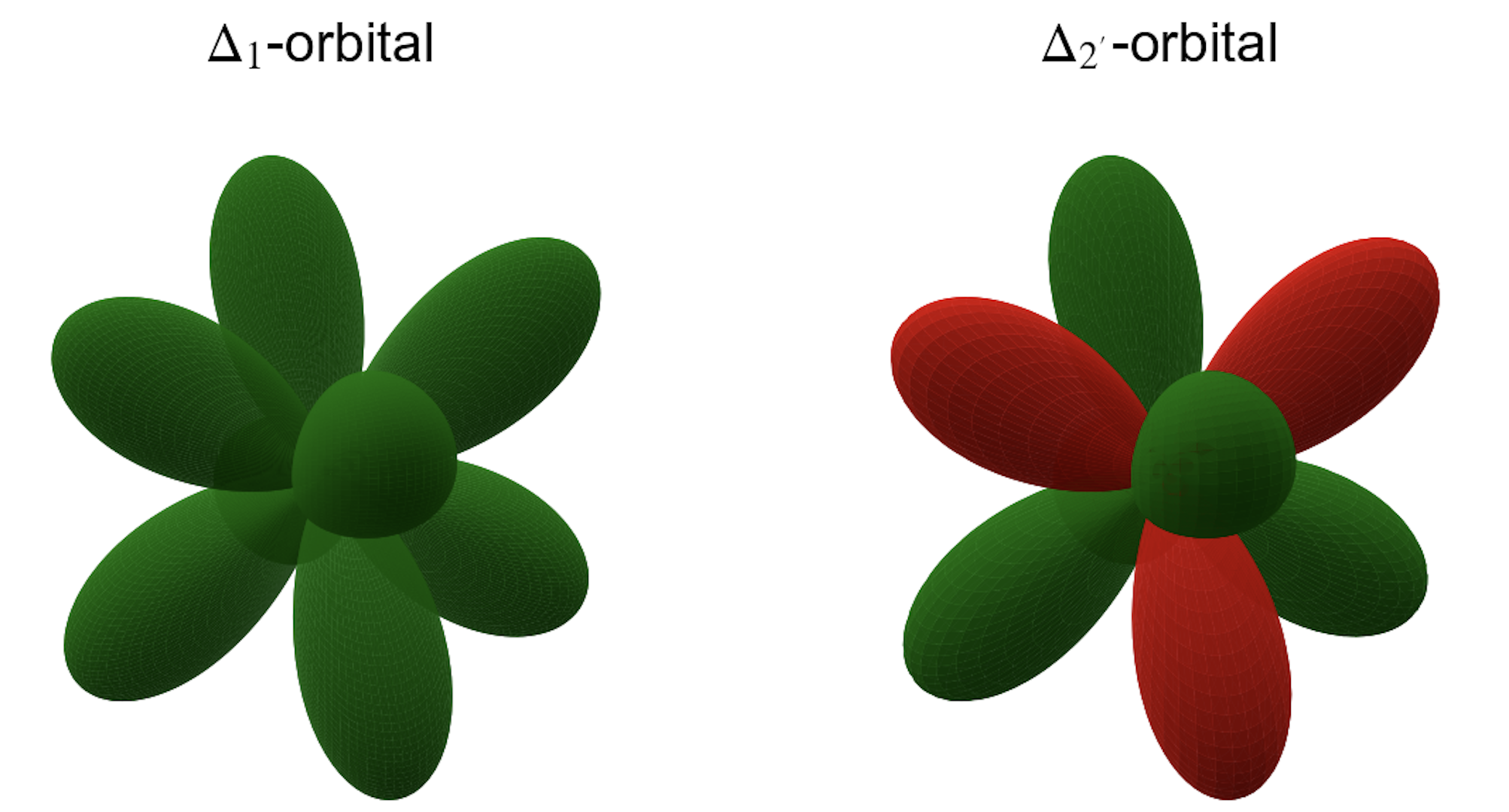}
    \caption{Real-space schematic building blocks of the degenerate $X_1$ representation in Eq.~\eqref{eq:decomposition}: Even (left) and odd (right) 
    components of local orbitals transforming according to the $\Delta_1$ and $\Delta_{2'}$ representations, respectively. The green and red lobes 
    indicate the positive and negative phases of the orbital wavefunctions, respectively. A suitable combination of these two components is sufficient 
    to construct glide eigenstates $\ket{a}$, $\ket{c}$ with symmetry properties analogous to those of the $X_1$ representation at the $X$ point 
    of the silicon Brillouin zone, as defined in Eq.~\eqref{eq:ab}. Residing on an 
    {\em effective Si lattice}, the orbitals $\ket{a}$ and $\ket{c}$ are two distinct but related linear combinations of the atomic orbitals 
    ($s,p,d,s^*$, etc.) on the physical Si lattice (see Appendix~\ref{sec:preciseorbitals}).}
    \label{fig:DeltaOrbitals}
\end{figure}

In this work, we focus on optimizing the parameters of a simple $2\times 2$ Hamiltonian defined on the $a$ and $c$ sublattices to achieve 
an accurate description of the silicon band structure. Since the hopping parameters are not calculated from first principles, the precise microscopic 
form of the $\ket{a}$ and $\ket{c}$ states is not essential for our purposes. We may therefore regard them as effective local orbitals constructed 
from linear combinations of local orbital components, such as those schematically illustrated in Fig.~\ref{fig:DeltaOrbitals}.
Having established a minimal real-space description of silicon valleys, we develop a systematic framework for incorporating external perturbations 
through modifications of the model parameters, demonstrating this approach in detail for shear strain $\varepsilon_{xy}$. This framework endows our 
conceptually simple local model with quantitative predictive power for studying real-space inhomogeneities at substantially reduced computational 
cost, by reducing the Hilbert-space dimension of each elementary unit cell from 20 to just 2.

A three-parameter two-band model, with parameters corresponding to the transverse and longitudinal effective masses, $m_t$ and $m_l$, and the 
displacement $k_1$ of the conduction-band minima from the $X$ point, reproduces the band structure in the vicinity of the valley minima but also 
gives rise to an unphysical minimum at $\Gamma$. We show that this spurious minimum can be eliminated by introducing a mechanism analogous to Wilson's 
mass term, which requires only one additional hopping parameter and yields an RMS deviation below $56$ meV. The resulting minimal two-band model 
therefore captures not only the low-energy valley physics but also the higher-energy dispersion along the $X\Gamma$ direction. Accurately describing 
the dispersion along this entire $\Delta$ line is important for capturing local intervalley processes. Although the accuracy of the model can be 
systematically improved by introducing further hopping parameters, we deliberately omit these additional terms for simplicity, as they are not 
essential for describing the low-energy valley physics.

The paper is organized as follows. In Sec.~\ref{sec:modelconstruction}, we discuss how the ingredients required by the 
non-symmorphic space-group symmetry at the $X$ point of silicon can be realized in real space. 
In Sec.~\ref{sec:basicproperties}, we demonstrate that our minimal basis of real-space (Wannier) orbitals faithfully 
reproduces the symmetry properties and representations required at the $X$ point. We further show that 
a four-parameter fit substantially improves the description of the band dispersion much away 
from the conduction-band minima.
In Sec.~\ref{sec:straineffect}, we demonstrate the symmetry completeness of our model by showing that it captures 
strain-induced effects in the correct symmetry channels, in agreement with the corresponding $k\cdot p$ theory. 
In section~\ref{sec:shearstrain} we establish how this correspondence can be exploited to systematically determine the strain-induced 
modifications of the four tight-binding parameters, by computing the corresponding deformation paramters from a
$20$-band tight-binding model of Niquet et al~\cite{Niquet2009}, thereby endowing our minimal model with quantitative predictive power.
We conclude the paper with a summary of our main results and an outlook on future directions

\section{Symmetry Foundations of the Minimal Local Model}
\label{sec:modelconstruction}
The conduction-band structure of silicon is characterized by two minima displaced from the $X$ point by $\pm k_1$, 
with $k_1\approx 0.15\times 2\pi/a$, where $a=0.5431$ nm is the silicon lattice constant, as shown in Fig.~\ref{fig:SiBands}. 
At the $X$ point, the two conduction bands are degenerate, and this degeneracy persists along the entire $XW$ line, 
forming a topological nodal line~\cite{Shtyk2020}. Upon moving away from $X$ towards $\Gamma$, the degeneracy 
is lifted and the two bands split into two bands
\begin{equation}
    X_1=\Delta_1+\Delta_{2'}.
    \label{eq:decomposition}
\end{equation}
The $\Delta_1$ (green) and $\Delta_{2'}$ (red) bands in Fig.~\ref{fig:SiBands} exhibit a Dirac-like crossing at 
the $X$ point~\cite{Hensel1965, Jafari2026}. Away from $X$, the two bands bend upwards with approximately parabolic 
dispersion, giving rise to two conduction-band minima displaced symmetrically by $\pm k_1$ from the $X$ point.
Eq.~\eqref{eq:decomposition} expresses a statement about representations: the two-dimensional representation $X_1$ decomposes into 
two one-dimensional representations. Physically, this decomposition implies that the degeneracy at the $X$ point is lifted along the $X\Gamma$ direction, 
giving rise to two distinct bands in Fig.~\ref{fig:SiBands}. Can we construct a real-space embodiment of this decomposition?

To develop an intuitive real-space picture, we begin by considering free electron bands. 
The two degenerate free-electron Bloch states at the $X$ point with $\mathbf{k}_X=(2\pi/a)(0,0,1)$, of the 
silicon Brillouin zone are given by~\cite{Jafari2026}
\begin{equation}
    X_1^\pm =
    \left[
        \cos(4\pi x/a)+\cos(4\pi y/a)
    \right]
    e^{\pm 2\pi i z/a}
    \label{eq:Xbands}
\end{equation}
where $a$ is the conventional cubic lattice constant of silicon.
We refer to this pair of states as the \textit{valleyor basis}~\cite{Jafari2026}, whose symmetry properties 
are dictated by the space-group symmetry at the \(X\) point.
Moving away from the \(X\)-point toward the $\Gamma$ point, lifts the degeneracy of these two orbitals, yielding states 
with \(\Delta_1\) and \(\Delta_{2'}\) symmetries as in Eq.~\eqref{eq:decomposition}~\cite{Dresselhaus2008,YuCardona2010}. 
Had we considered the \(X_1^\pm\) Bloch functions for valleys along the \(k_x\) or \(k_y\) directions, 
their plane-wave components would instead involve \(\exp(\pm 2\pi i x/a)\) or \(\exp(\pm 2\pi i y/a)\), respectively. 
The corresponding even and odd linear combinations would then have definite even and odd parity under \(x\to -x\) or \(y\to -y\), respectively.
In this work, we restrict our attention to the pair of valleys along the $k_z$ axis.

The aim of this paper is to establish a connection between this basis and the real-space sublattice degree of freedom 
by constructing a real-space picture of the decomposition~\eqref{eq:decomposition} on an \textit{effective Si lattice}.

If we were to imagine two local objects without any prior reference to the band structure at the $X$ point, a natural starting point would be the 
even and odd local orbitals $\Delta_1$ and $\Delta_{2'}$, shown schematically in Fig.~\ref{fig:DeltaOrbitals}. The only properties we assign to 
these orbitals are their parities, encoded in the sign structure of their green (positive-phase) and red (negative-phase) lobes. 
This sign structure allows to associate them with the $\Delta_1$ and $\Delta_{2'}$ representations of the $C_{4v}$ group~\cite{Dresselhaus2008}. 
In this picture, $\Delta_1$ represents the even component of a local object, while $\Delta_{2'}$ represents its odd component.
These orbitals differ from conventional atomic orbitals, such as $s$, $p$, and $d$. In silicon, they can be constructed as linear combinations of 
such atomic orbitals localized on the two physical FCC sublattices, $1$ and $2$. Our aim is to use these schematic orbitals to construct 
\textit{the relevant degrees of freedom $\ket{a}$ and $\ket{c}$, which are eigenstates of the glide operation} of the silicon lattice. 
It turns out that, these effective orbitals provide a 
minimal description of the degrees of freedom associated with the silicon conduction-band valleys, without introducing numerous additional bands at 
energies far away from the physical qubit states near the valley minima.

If needed, comparison with the $20$-band tight-binding calculations of Niquet and coworkers~\cite{Niquet2009}, or with other electronic-structure methods, 
can be employed to determine the precise atomic-orbital content of the schematic $\Delta_1$ and $\Delta_{2'}$ orbitals,
or the effective $\ket{a}$ and $\ket{c}$ orbitals in terms of the underlying atomic 
orbitals on the physical FCC sublattices $1$ and $2$ of silicon (see Appendix~\ref{sec:preciseorbitals}). 
For constructing our minimal model, whose parameters 
will be determined by fitting, however, this detailed atomic-orbital content is not required. We therefore retain the schematic representations shown in 
Fig.~\ref{fig:DeltaOrbitals}. A detailed description of the atomic-orbital composition of the effective orbitals becomes relevant when the hopping parameters 
are computed from first-principles or other reference electronic-structure methods. For our purposes, it is sufficient to retain both the constant-sign 
and sign-changing components shown in Fig.~\ref{fig:DeltaOrbitals}, since both play an important role in describing gauge field content of certain strain-induced effects.

We now turn to the construction of effective degrees of freedom on an effective Si lattice. 
As a starting point, we note that the diagonal translation $T=(a,a,a)/4$ (which is not a point-group 
symmetry of the silicon lattice, but is useful to examine) acts on the basis~\eqref{eq:Xbands} as follows:
\begin{equation}
    TX_1^\pm
    =
    -e^{\pm i\pi/2}X_1^\pm
    =
    \mp i X_1^\pm,
\end{equation}
or in matrix form it is represented by
\begin{equation}
    T\doteq -i\tau_3. \label{eq:Tpmrep}
\end{equation}
We will see soon that the eigenvalues $\tau_3=\pm 1$, which label the two valleyor states $|X_1^\pm\rangle$ introduced above, 
also characterize the chirality of the Dirac dispersion along the longitudinal direction, corresponding to 
right-moving ($+z$ direction) and left-moving ($-z$ direction) states, respectively.

The structure of $|X_1^\pm\rangle$ encodes an essential nonsymmorphic feature of the lattice. In particular, the phase 
factor $-i$ is characteristic of the $X$ point. 
To see the origin of the $-i$ factor, consider the plane-wave component of a Bloch state, 
$e^{i\tau_3 k_z z}$, evaluated at $z=a/4$, which in the real space characterizes the relative displacement of the $a$ and $c$ sub-lattices 
of the silicon structure along the $z$ axis. The representation~\eqref{eq:Tpmrep} implies that for $z=a/4$, 
shifting the origin of $k_z$ from the $\Gamma$ point to the $X$ point i.e., 
$k_z\to k_z-2\pi/a$, gives rise to the factor $-i\tau_3$.

\begin{figure}[t]
    \centering
    \includegraphics[width=0.48\linewidth]{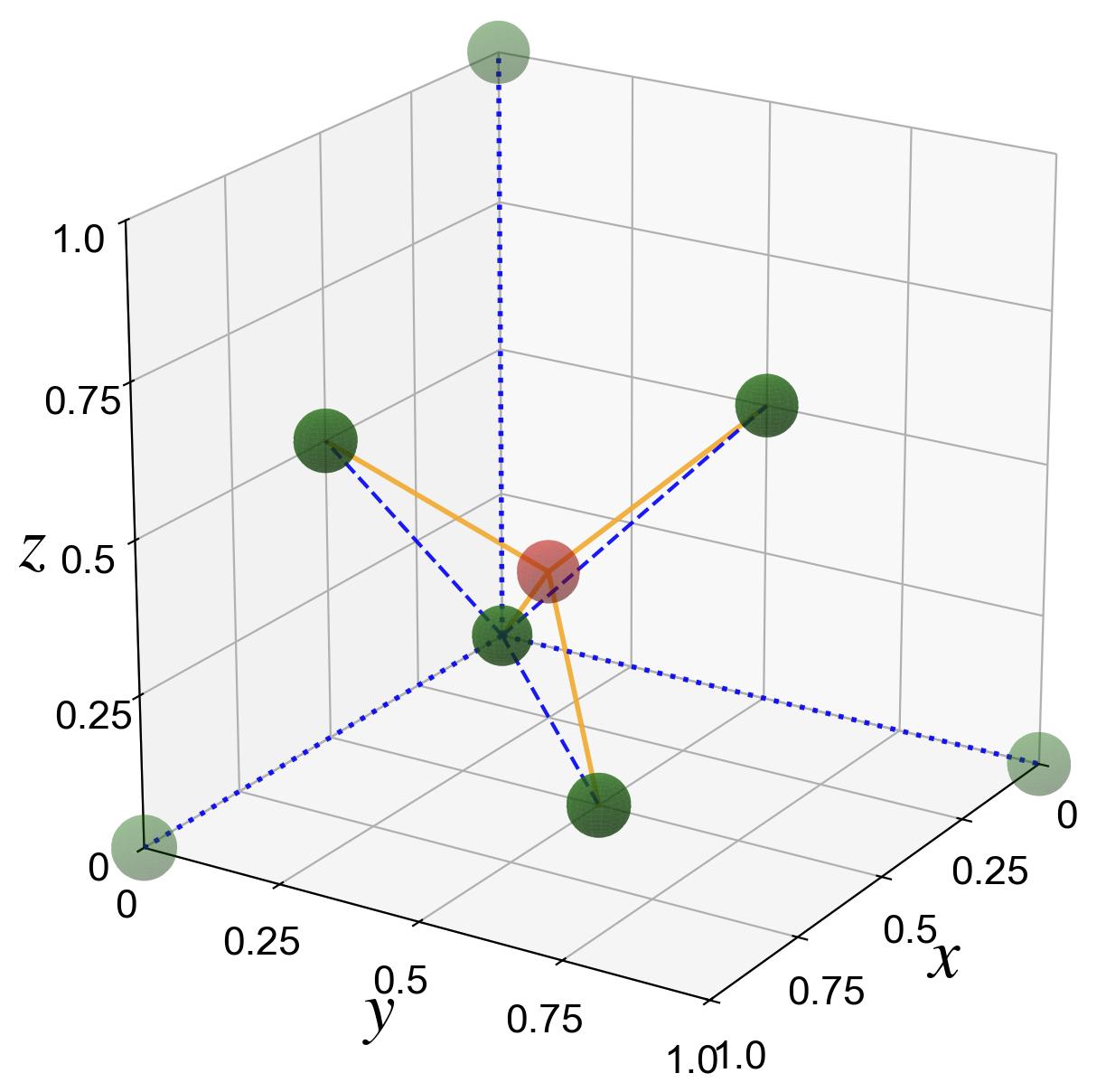}
    \includegraphics[width=0.48\linewidth]{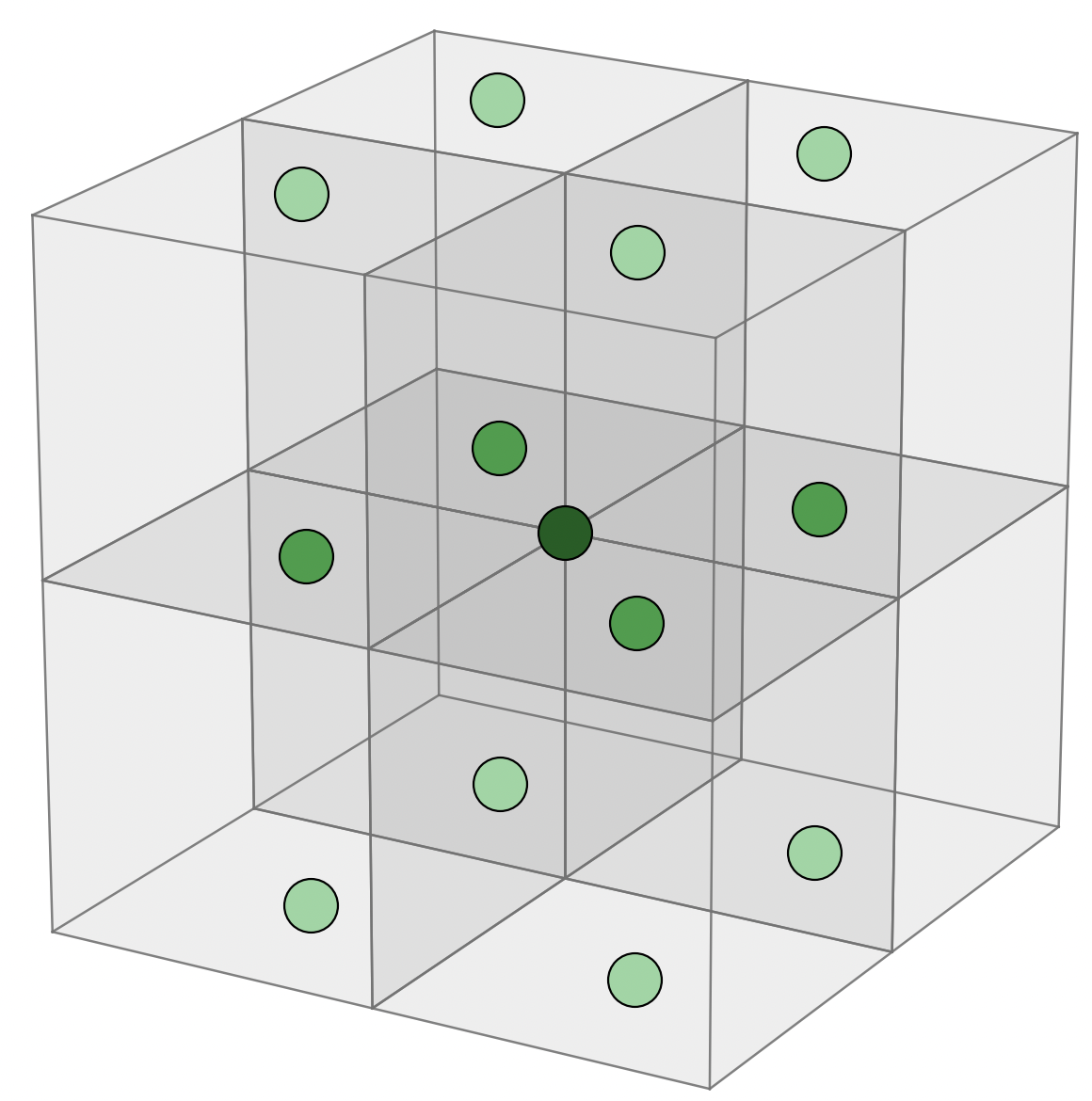}
    \caption{(Left) Effective orbitals $\ket{a}$ and $-i\ket{c}$ states (shown in green and red, respectively), arranged on the anion and cation 
    FCC sublattices of the effective Si lattice. The lattice constant is $a=0.5431$ nm. This arrangement constitutes 
    a symmetry-faithful representation of the physical silicon that reproduces its valley bands. The orange solid lines indicate 
    the inter-sublattice hopping $t_d$ along the $[111]$ directions. The blue lines indicate intra-sublattice hopping along 
    the $[001]$ (dashed lines) and $[011]$ (dotted lines) directions, with amplitudes $t_{1.0}$ and $t_{0.5}$, respectively. 
    The same hopping processes occur within the $c$ sublattice, but are omitted for clarity. 
    These three hopping parameters can be determined from the displacement $k_1$ of the silicon valley minima from 
    the $X$ point and the longitudinal and transverse effective masses, $m_l$ and $m_t$.
    (Right) Additional hopping terms introduced to improve agreement with the $sp^3d^5s^*$ bands. Eight unit cells, each of size $a$, 
    are shown, with a central $a$-site orbital (dark green). The first set of face-centered neighbors in the $z=0$ plane (green) 
    is identical to that shown in the left panel. The second set of face-centered neighbors (light green) is obtained by translating 
    the $z=0$ layer to $z=\pm a$, yielding eight additional face-centered neighbors. Similarly, two sets of eight neighbors occur 
    in each of the $x=\pm a$ and $y=\pm a$ planes (not shown).
    These 24 additional face-centered sites introduce a fourth hopping parameter, $t_{1.5}$, which remedies the limitations of 
    the three-parameter fit (see Fig.~\ref{fig:threehop}).
    }
    \label{fig:abLattice}
\end{figure}

However, the operation $T$ is not a symmetry of the silicon lattice. Rather, it maps a point $a$ on one FCC sublattice of silicon
onto a point $c$ on the other FCC sublattice, but maps $c$ to nowhere on the Si lattice.
We need to consider the glide operator $g=m_zT$~\cite{YuCardona2010}, where $m_z:z\to -z$ denotes reflection about the $z=0$ plane.
The glide operation constitutes a fundamental nonsymmorphic symmetry of the silicon lattice. 
In the basis~\eqref{eq:Xbands}, it is represented by $g\doteq -i\tau_1$. Since the decomposition~\eqref{eq:decomposition} of the 
degenerate bands at the $X$ point permits arbitrary linear combinations of the basis states, we can choose a new basis in 
which the glide operator is diagonal:
\begin{equation}
    |a\rangle=\frac{|X_1^+\rangle+|X_1^-\rangle}{\sqrt 2},~~~
    |c\rangle=\frac{|X_1^+\rangle-|X_1^-\rangle}{\sqrt 2}.
    \label{eq:ab}
\end{equation}
These combinations of the valleyor states $|X_1^\pm\rangle$ defined are introduced earlier in a different context~\cite{Jones1960BZ}. 
To understand why we label these states $a$ (anion) and $c$ (cation), we note that the glide operator $g$ acts in the basis~\eqref{eq:ab} as follows:
\begin{equation}
    g\ket{a}=-i\ket{a},~g\ket{c}=i\ket{c}\rightarrow g\doteq-i\tau_3,~~~(ac\mbox{ basis})
    \label{eq:gab}
\end{equation}
which is diagonal by construction. In the same basis the translation $T$ becomes non-diagonal
\begin{eqnarray}
    T\ket{a}=-i\ket{c},~T\ket{c}=-i\ket{a}\rightarrow T\doteq-i\tau_1.~~~(ac\mbox{ basis})
    \label{eq:Tac}
\end{eqnarray}
This equation shows that the states $\ket{a}$ and $\ket{c}$, which diagonalize the glide operator, are mapped onto each other 
by the translation $T$. To clarify this statement, let us temporarily gauge transform Eq.~\eqref{eq:Tac} as $\ket{\tilde c}=-i\ket{c}$, such that
\begin{equation}
    T\ket{a}=\ket{\tilde c},~(-T)\ket{\tilde c}=\ket{a}.
    \label{eq:Tgauged}
\end{equation}
This suggests that the real states $\ket{a}$ and $\ket{\tilde c}$ are mapped onto one another by the translations $T$ and $-T$, 
respectively. We can therefore identify these states with orbitals localized at the anion ($a$) and cation ($c$) FCC sites of 
an \textit{effective silicon lattice}. The physical silicon lattice, comprising two FCC sublattices labeled $1$ and $2$, provides 
the underlying atomic orbitals ($s,p,d,s^*$, etc.) from which the $\ket{a}$ and $\ket{c}$ states of our model on the effective 
silicon lattice can be constructed. The corresponding construction is presented in Appendix~\ref{sec:preciseorbitals}. 
For our purposes, however, the details of the linear combinations of atomic orbitals can be set aside. Instead, we can work with 
a schematic picture in which local orbitals with $\Delta_1$ and $\Delta_{2'}$ symmetries are assigned to the sites of the physical 
lattice, as illustrated in Fig.~\ref{fig:DeltaOrbitals}. The resulting effective states $\ket{a}$ and $\ket{c}$ are then constructed 
as appropriate linear combinations of the states of the physical silicon lattice and arranged on the effective silicon lattice shown 
in the left panel of Fig.~\ref{fig:abLattice}.

The phase factor $-i$ in Eq.~\eqref{eq:Tpmrep} arises from the translation of the valleyor (Bloch) states between the silicon monolayers by 
a distance of $\pm a/4$. In the real-space representation of the $\Delta_1$ and $\Delta_{2'}$ orbitals, however, 
the same phase factor serves, as in Eq.~\eqref{eq:Tgauged}, to ensure that the corresponding orbitals are real-valued.
Eqs.~\eqref{eq:Tac} and~\eqref{eq:Tgauged} show that the conventional tight-binding labels $a$ and $c$ for anion and cation 
sub-lattices~\cite{Jancu1998} are particularly apt for the glide eigenstates. In summary, the basis~\eqref{eq:ab} not only 
diagonalizes the glide operator $g$, but also establishes a connection between the valleyor basis~\eqref{eq:Xbands} 
and its real-space embodiment in terms of orbitals localized on the FCC sub-lattices labeled $a$ and $c$.

To further elaborate on the implications of the factor $-i$, note that 
the representations $g\doteq-i\tau_1$ in the valleyor basis or $g\doteq-i\tau_3$ in the $ac$ basis of Eq.~\eqref{eq:gab} 
are both anti-unitary and satisfy $g^2=-\mathbb{1}$. This algebraic
relation is reminiscent of that of the anti-unitary time-reversal
operator acting on spinor states $\ket{\uparrow}$ and $\ket{\downarrow}$,
for which $\mathcal{T}\doteq i\sigma_y$ and $\mathcal{T}^2=-\mathbb{1}$ underlies the Kramers
degeneracy~\cite{Sakurai2020}. In the present case, however, the
corresponding algebra originates from the nonsymmorphic nature of the
silicon lattice and the resulting projective representations of its
space group.

As we will show in the next section, 
the effective orbitals $\ket{a}$ and $\ket{c}$ represented by the green and red circles in the left panel of Fig.~\ref{fig:abLattice}, 
faithfully reproduce the silicon valley bands. We refer to the resulting basis, in both real and $\vec k$-space, as the $ac$ basis.
This construct suggest that, in order to build a symmetry faithful model, each site of the silicon lattice must be assigned either
of the $a$ or $c$ partners, rather than treating all sites as identical "atoms" with many atomic orbitals. 
This is a defining characteristic of our model, that leads to replacement of the valley label with an equivalent real-space label, 
$a$ or $c$. A perfect silicon lattice can thus be viewed as an Ising-like "antiferrovalley" arrangement of green ($a$) and red ($c$) 
effective orbitals on the effective Si lattice shown in Fig.~\ref{fig:abLattice}.
The underlying Ising-like (green/red) degree of freedom in the present model may give rise to interesting Ising–fermion couplings 
and associated physical phenomena~\cite{Berg2016}, which we leave for future investigation.

\section{Microscopic Construction of the Two-Band Hamiltonian}
\label{sec:basicproperties}
The purpose of this section is to demonstrate that arranging the $\ket{a}$ and $\ket{c}$ orbitals on 
the anion and cation sites of an effective silicon lattice provides a natural explanation for two fundamental properties of 
the physical silicon: 
(1) the difference between the longitudinal and transverse effective masses, $m_l$ and $m_t$, and 
(2) the displacement $k_1$ of the conduction-band minima from the high-symmetry point $X$. 
To demonstrate how this simple model accounts for the above properties, we first show that these physical 
constraints uniquely determine the three hopping parameters in its $k\cdot p$ limit. In this limit
we derive analytical expressions for the hopping parameters in terms of $k_1$, $m_t$, and $m_l$. 
This description can be slightly improved by enforcing the above constraints beyond the $k\cdot p$ approximation. 
However, a major unphysical feature persists: the appearance of a deep conduction band minimum at the $\Gamma$ point, 
which cannot be eliminated by fitting only three parameters. We therefore introduce an additional hopping parameter 
to remove this spurious minimum, following a strategy analogous to Wilson's mass term.

In Fig.~\ref{fig:abLattice}, three hopping parameters are defined as follows: The orange lines connecting the 
two sublattices represent the inter-sublattice hopping amplitude $t_d$ alond the diagonal bond $a(1,1,1)/4$, while the blue broken lines indicate 
hopping between sites within the same FCC sublattice. Intra-sublattice hopping over a displacement $\mathbf{R}$ is 
denoted by $t_{\lambda}$ with $\lambda=R^2/a^2$ which is always an integer or a half-integer on a FCC lattice. 
In particular, the blue dashed lines in Fig.~\ref{fig:abLattice}, corresponding to 
hopping to the nearest face-centered neighbors, represent $t_{0.5}$. The blue dotted-dashed lines indicate hopping 
along the $x$, $y$, and $z$ axes to sites within the same cube, at a distance $R^2=a^2$, and are associated with $t_{1.0}$. 
The right panel of Fig.~\ref{fig:abLattice} illustrates hopping to the more distant face-centered sites on the same FCC sublattice ($a$)
at $R^2=1.5a^2$, by an amplitude $t_{1.5}$. These sites are shown in light green to distinguish them as more distant neighbors. The same hoppings
hold for the other FCC sublattice ($c$). 

Since we treat the degenerate orbitals residing on the $a$ and $c$ sites as an internal degree of freedom, analogous to a color or pseudospin label, 
we expect an associated color symmetry. In broad terms, the two valleys along the $\pm k_z$ directions can be mapped onto each other by a $\pi$ rotation 
about either the $x$ or $y$ axis. For concreteness, let us consider the rotation $C_{2x}$. As shown in Appendix~\ref{sec:preciseorbitals}, this operator 
anti-commutes with the glide operator $g$. Consequently, the two effective states being eigen-states of glide operator 
are related by $\ket{c}=C_{2x}\ket{a}$. We can therefore use the invariance of the Hamiltonian under $C_{2x}$, namely $C^\dagger_{2x}HC_{2x}=H$, to obtain
\begin{equation}
    \bra{c}H\ket{c}=
    \bra{a}C^\dagger_{2x} H C_{2x}\ket{a}=\bra{a}H\ket{a} \to H_{cc}=H_{aa}.
    \label{eq:aaeqcc}
\end{equation}
We emphasize that this symmetry constraint applies to our effective lattice only for pristine silicon. It reduces the number of independent tight-binding 
hopping parameters without compromising the fidelity of our minimal model. External perturbations, such as shear strain, break the $C_{2x}$ symmetry 
and can therefore give rise to unequal diagonal perturbation matrix elements, $\delta H_{aa}$ and $\delta H_{cc}$. This difference produces a contribution 
proportional to $\tau_3$ in the $ac$ basis.
For the off-diagonal elements, Hermiticity allows us to obtain $H_{ac}$ directly from $H_{ca}$ through $H_{ac}=H_{ca}^*$. 
Thus, for pristine silicon, the two independent matrix elements to be evaluated are $H_{aa}$ and $H_{ca}$, which we calculate below.
\subsection{The Inter-Sublattice Hopping}
The inter-sublattice hopping between the anion ($a$) and cation ($c$) sites, denoted by $t_d$, plays a special role in the model and is therefore 
considered first. As indicated by the orange lines in Fig.~\ref{fig:abLattice}, this hopping occurs along the four body-diagonal directions:
\begin{equation}
    \frac{a}{4}(1,1,1),~\frac{a}{4}(\bar 1,\bar 1,1),~\frac{a}{4}(1,\bar 1,\bar 1),~\frac{a}{4}(\bar 1,1,\bar 1).
\end{equation}
These are the only contributions to the off-diagonal matrix element $H_{ca}$, which is therefore given by
\begin{eqnarray}
        H_{ca}^{\Gamma}&=&-4t_d\cos(k_xa/4)\cos(k_ya/4)\cos(k_za/4)\nonumber\\
        && -4it_d\sin(k_xa/4)\sin(k_ya/4)\sin(k_za/4).
        \label{eq:Gammaca}
\end{eqnarray}
The superscript $\Gamma$ indicates that the origin of $\vec k$-space is chosen at the $\Gamma$ point.
Here, we assume that hopping from $c$ site in Fig.~\ref{fig:abLattice} to $a$ sites in the downward ($-z$) direction 
connects to $a$ sites whose $xy$ coordinates are displaced by either $a(1,1)/4$ or $a(\bar{1},\bar{1})/4$. 
The additional (conventional) minus sign can be attributed to the red lobes (negative phase) of the $c$-site orbital facing the 
green lobes (positive phase) of the $a$-site orbitals. This follows from the fact that the effective $a$ and $c$ orbitals on the effective Si 
lattice have even and odd parity, respectively, under the appropriately defined inversion symmetry of the silicon lattice
that requires to follow the inversion with respect to a lattice site by the translation $T$.~\footnote{
On the Si lattice, inversion of an $a$ site about a neighboring $c$ site maps it onto an unoccupied position that does not belong to the Si lattice. 
To map this position back onto the lattice, the inversion $I:\mathbf{r}\to -\mathbf{r}$ must therefore be followed by a diagonal translation 
$\pm T=\pm a(1,1,1)/4$. The appropriate inversion operation for the Si lattice is thus $I'=I\cdot T$~\cite{YuCardona2010}.
}

\subsection{The Intra-Sublattice Hopping}
The intra-sublattice hopping processes, denoted by $t_{\lambda}$, involve the following neighboring sites:
\begin{itemize}
    \item Face-centered sites in the $z=0$, $x=0$, and $y=0$ planes, with hopping amplitude $t_{0.5}$.
    \item Sites along the cube edges (i.e., along the $x$, $y$, and $z$ axes), with hopping amplitude $t_{1.0}$.
    \item In hindsight, anticipating a four-parameter fit, we additionally include hopping to face-centered sites in 
    the $z=\pm a$ planes (shown in the right panel of Fig.~\ref{fig:abLattice}), as well as in the $x=\pm a$ and $y=\pm a$ planes (not shown).
\end{itemize}
The above hopping processes give the following matrix element
\begin{widetext}
\begin{eqnarray}
    H^\Gamma_{aa}&=&+2t_{1.0}\left[\cos(k_xa)+\cos(k_ya)+\cos(k_za)\right]\nonumber\\
    &&+4t_{0.5}\left[\cos\frac{k_xa}{2}\cos\frac{k_ya}{2}+\cos\frac{k_ya}{2}\cos\frac{k_za}{2}+\cos\frac{k_za}{2}\cos\frac{k_xa}{2} \right]\nonumber\\
    &&+8t_{1.5}\left[\cos\frac{k_xa}{2}\cos\frac{k_ya}{2}\cos(k_za)+\cos\frac{k_ya}{2}\cos\frac{k_za}{2}\cos(k_xa)+\cos\frac{k_za}{2}\cos\frac{k_xa}{2}\cos(k_ya) \right].
    \label{eq:Haa}
\end{eqnarray}
Let us compare the first terms in the second and third lines. They have identical $k_x$ and $k_y$ dependence, whereas 
the additional factor $\cos(k_za)$ in the third line originates from the displacement of the corresponding planes to $z=\pm a$ 
in Fig.~\ref{fig:abLattice}. These displacements introduce Bloch phase factors $\exp(\pm ik_za)$, which combine to yield the 
factor $2\cos(k_za)$.
The terms introduced above already capture the essential features of the silicon valleys. To demonstrate this, we choose the longitudinal direction as $k_{||}=k_z$ and shift the origin of $\vec k$-space from $\Gamma$ to the $X$ point along the $k_z$ axis, $k_X=2\pi (0,0,1)/a$, by making the substitution $k_z\to k_z-2\pi/a$ in the $ac$ basis~\footnote{\label{fn:XShift}By shifting the origin to the $X$ point, $\cos k_z a$ remains unchanged, while the phase of $\cos(k_z a/2)$ shifts by $\pi$, causing it to change sign. Furthermore, $\cos(k_z a/4)\to \sin(k_z a/4)$ and $\sin(k_z a/4)\to -\cos(k_z a/4)$.}. This gives
\begin{eqnarray}
    H^{X}&=&+2t_{1.0}\left[\cos(k_xa)+\cos(k_ya)+\cos(k_za)\right]\tau_0\nonumber\\
    &&+4t_{0.5}\left[\cos\frac{k_xa}{2}\cos\frac{k_ya}{2}-\cos\frac{k_ya}{2}\cos\frac{k_za}{2}-\cos\frac{k_za}{2}\cos\frac{k_xa}{2} \right]\tau_0\nonumber\\
    &&+8t_{1.5}\left[\cos\frac{k_xa}{2}\cos\frac{k_ya}{2}\cos(k_za)-\cos\frac{k_ya}{2}\cos\frac{k_za}{2}\cos(k_xa)-\cos\frac{k_za}{2}\cos\frac{k_xa}{2}\cos(k_ya) \right]\tau_0\nonumber\\
    &&-4t_d\cos(k_xa/4)\cos(k_ya/4)\sin(k_za/4)\tau_1-4t_d\sin(k_xa/4)\sin(k_ya/4)\cos(k_za/4)\tau_2~~~~~(ac\mbox{ basis}).
    \label{eq:HXac}
\end{eqnarray} 
\end{widetext}

\subsection{Microscopic Origin of the Effective-Mass Anisotropy}
The first key property of silicon captured by the $\tau_0$ component of the above effective Hamiltonian is the difference between 
the transverse and longitudinal effective masses. To clarify this point, we neglect $t_{1.5}$ for simplicity and expand the first two
lines of the Hamiltonian around the $X$ point to obtain the parabolic contributions:
\begin{equation}
    H^X_{aa}=-{t_{1.0} }a^2 (k_x^2+k_y^2)+(t_{0.5}-t_{1.0})a^2 k_z^2.
\end{equation}
Identifying this expansion with the parabolic dispersion~\cite{YuCardona2010,Jafari2026}
\begin{equation}
    H_{aa}=\frac{\hbar^2}{2m_t}(k_x^2+k_y^2)+\frac{\hbar^2}{2m_l}k_z^2,
\end{equation}
reveals the somewhat counterintuitive result that the transverse effective mass $m_t$ is determined solely by the hopping amplitude $t_{1.0}$, 
whereas the longitudinal effective mass $m_l$ depends on the difference between $t_{1.0}$ and the hopping amplitude $t_{0.5}$ to the face-centered neighbors. 
These relations can also be inverted to express the hopping parameters $t_{1.0}$ and $t_{0.5}$ directly in terms of the effective masses.
\begin{equation}
    t_{1.0}=-\frac{\hbar^2}{2m_ta^2},~~~
    t_{0.5}=\frac{\hbar^2}{2a^2}\left(\frac{1}{m_l}-\frac{1}{m_t}\right)
    \label{eq:mtml}
\end{equation}

\begin{table}[t]
    \centering
    \begin{tabular}{|l|l|l|l|}
    \toprule \hline 
        Hopping & 3-parameter      & 3-parameters & 4-parameters \\
        (meV)   & ($k\cdot p$ fit) & (Eq.~\eqref{eq:HXac} fit) & (least square) \\
                 \hline 
        $t_{0.5}$  & $-536$  & $-273$ & $1.6$ \\
        $t_{1.0}$  & $-680$  & $-647$ & $-317.9$ \\
        $t_{1.5}$  & $0$     & $0$    & $91.6$\\
        $t_d$      & $-277$  & $-575$ & $275.5$ \\
        \hline 
                 
    \end{tabular}
    \caption{Hopping parameters for the two-band model. The second and third columns list the parameters $(t_{0.5},t_{1.0},t_d)$ obtained 
    by fitting the model to reproduce the values of $m_t$, $m_l$, and $k_1$ determined from the 20-band model~\cite{Niquet2009}. 
    In the second column, the hopping parameters are determined using the $k\cdot p$ expressions~\eqref{eq:mtml} and~\eqref{eq:k1t111}, 
    whereas the third column is obtained by fitting the full Hamiltonian~\eqref{eq:HXac}. The last column presents an improved 
    four-parameter model, in which an additional hopping term $t_{1.5}$ is introduced following Wilson's mass trick to eliminate the 
    unphysical minimum at the $\Gamma$ point (see Fig.~\ref{fig:threehop}). The additional hopping parameter $t_{1.5}$ describes 
    hopping to face-centered sites in the $z=\pm a$ planes, as well as the corresponding sites in the $x=\pm a$ and $y=\pm a$ planes 
    (see the right panel of Fig.~\ref{fig:abLattice}). For this four-parameter model, we use a least-squares fit, relaxing the hard
    constraints on the effective masses and valley displacement. The resulting approximate values 
    turn out to be $(m_t,m_l,k_1)=(0.194m_e,0.896m_e,0.1545\times 2\pi/a)$.}
    \label{tab:fitparams}
\end{table}

\subsection{Microscopic Origin of the Valley Minima Displacement}
The off-diagonal terms of Eq.~\eqref{eq:HXac} also encode the microscopic origin of the displacement of the valley minima 
from the $X$ point. To elucidate this, we compare these terms with their $k\cdot p$ counterparts in the valleyor basis~\cite{Jafari2026}. 
The transformation from the sublattice $ac$ basis to the valleyor basis~\eqref{eq:Xbands} is given by
\begin{equation}
    \tau_2\to \tau_2,~~\tau_1\to\tau_3,~~\tau_3\to -\tau_1.~~~(ac\mbox{ to valleyor basis})
    \label{eq:actovalleyor}
\end{equation}
After transforming to the valleyor basis and expanding the Hamiltonian around the $X$ point, now located at $k_x=k_y=k_z=0$, 
the terms proportional to the Pauli matrices become
\begin{eqnarray}
    H^{X}_{2{\rm-bands}} \supset -t_dak_z \tau_3 +\frac{t_da^2}{4}k_xk_y\tau_2.~~~(\mbox{near }X)
\end{eqnarray}
The above expression faithfully reproduces the $k\cdot p$ form of the off-diagonal terms derived 
previously~\cite{Jafari2026,Steinschuld-SOV,Steinschuld-Nonperturbative}:
\begin{eqnarray}
    H^X_{k\cdot p}\supset +\frac{\hbar^2 k_1}{m_l}k_z \tau_3 +\kappa k_xk_y\tau_2.~~~(\mbox{valleyor invariant})
    \label{eq:tnl}
\end{eqnarray}
This allows us to identify the valley displacement $k_1$ directly in terms of the inter-sublattice hopping amplitude $t_d$:
\begin{equation}
     \hbar \frac{\hbar k_1}{m_l}=-t_d a.
     \label{eq:k1t111}
\end{equation}
Using the velocity at the $X$ point, $v_l=\hbar k_1/m_l=2.29\times 10^{5}$ m/s~\cite{Niquet2009}, together with the lattice 
constant $a=0.5431$ nm, we obtain $t_d=-277$ meV. Crude estimates of $t_{1.0}$ and $t_{0.5}$ can be obtained from Eq.~\eqref{eq:mtml}; 
these are summarized in the second column of Table~\ref{tab:fitparams}. 

\subsection{Valley Index and Dirac Chirality}
Incorporating the displacement of valley minima $\pm k_1$ into the inter-sublattice hopping energy scale $t_d$ between the $a$ and $c$ 
sublattices is tantamount to treating $k_1$ as an internal degree of freedom in the $ac$ basis, or equivalently, in valleyor space.
If this were the only term in the Hamiltonian, the velocity $v_l$ (also proportional to the offset $k_1$ of the valleys around $X$), 
now directly determined by $t_d$, would define a Dirac dispersion comprising right-moving ($+1$ chirality) and left-moving ($-1$ chirality) 
modes along the $z$ direction. 
The chirality is represented by the Pauli matrix $\tau_3$, whose eigenvalues distinguish these two modes.
The same $\tau_3$ matrix also labels the valleyor states $X_1^\pm$. Thus, the valley degree of freedom can equivalently be interpreted as 
the chirality of the Dirac-like dispersion at the $X$ point which is linear in $k_z$~\cite{Jafari2026}. 
This observation suggests a fruitful direction for further exploration, namely to identify the analogue of the chiral anomaly 
in such a mixed Dirac–parabolic bands and investigating how it manifests itself in qubit behavior~\footnote{One might refer to 
this as a one-third-Dirac band, since the Dirac-like dispersion is restricted to a single spatial direction and remains parabolic
in two other transverse directions.}.

\begin{figure}[t]
    \centering
    \includegraphics[width=0.49\linewidth]{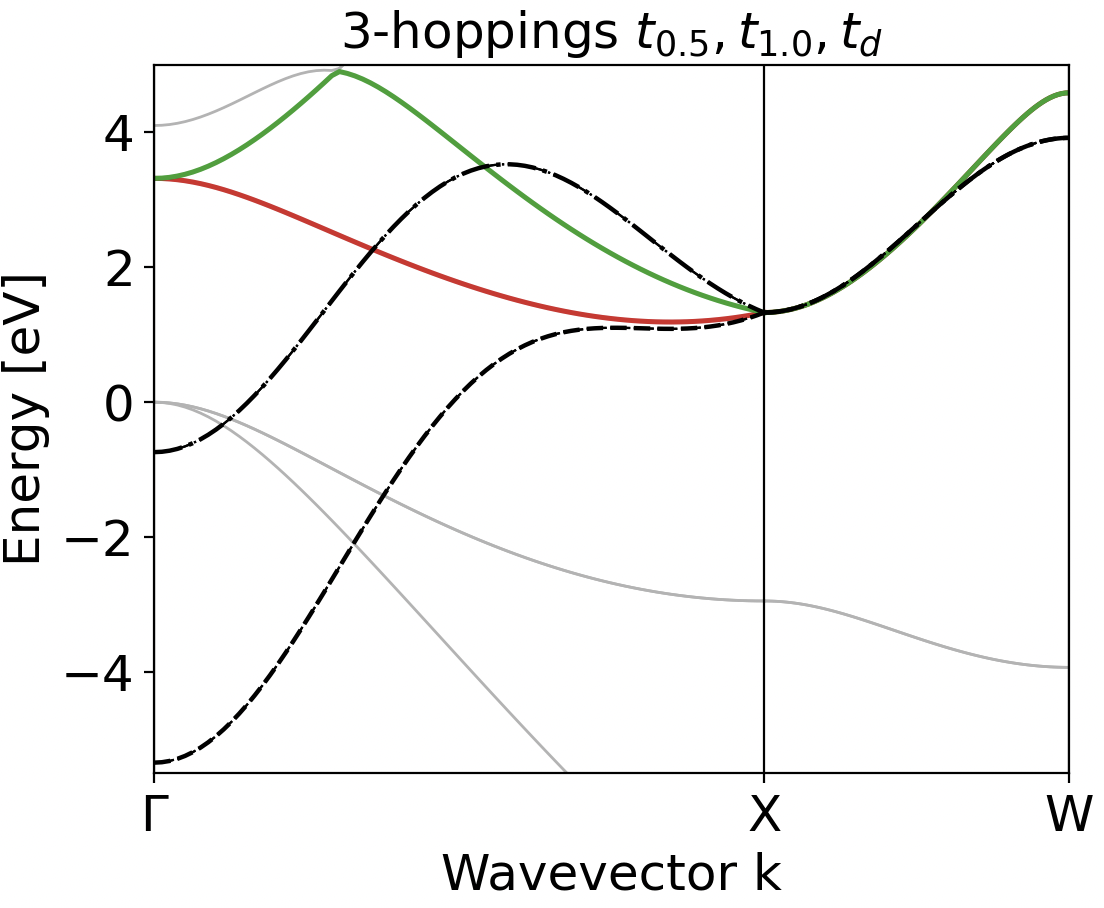}
    \includegraphics[width=0.49\linewidth]{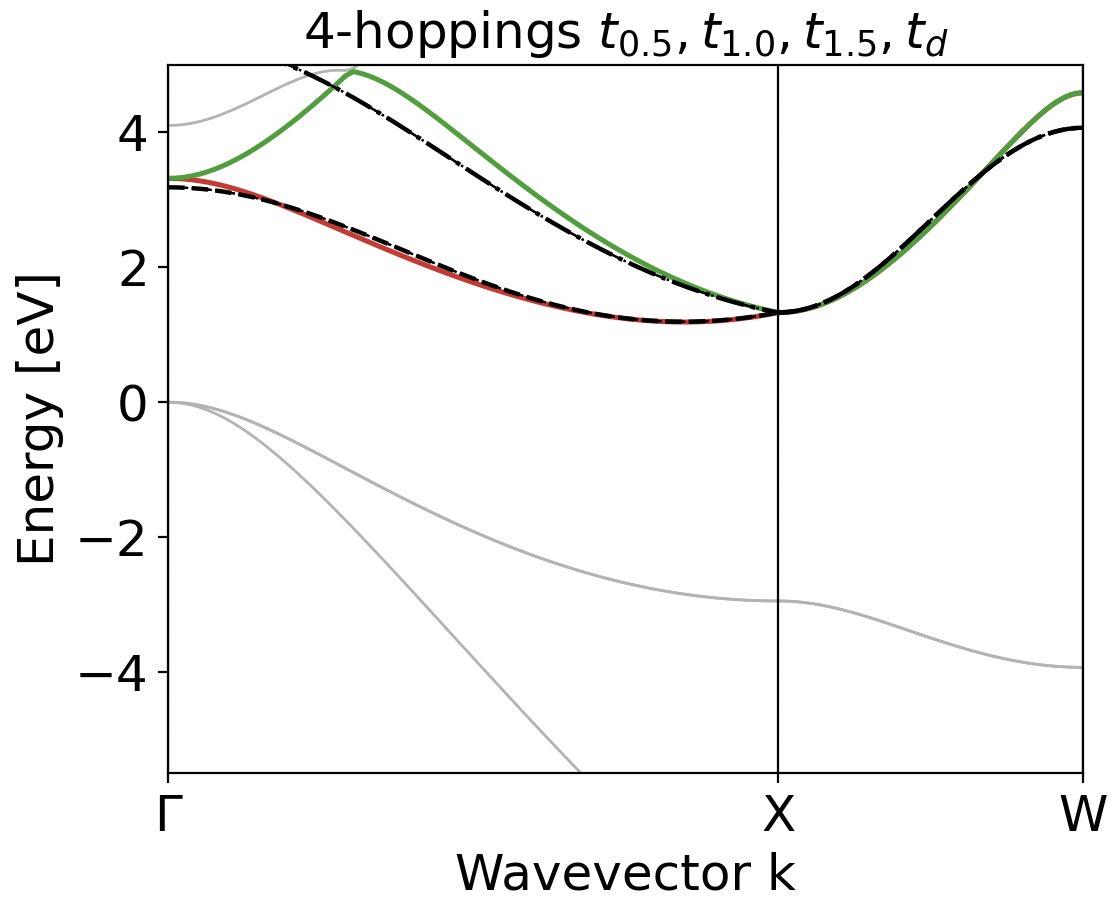}
    \caption{Comparision between the silicon valley bands from the $20$-band tight-binding (red and green)
    with the $2$-band model (dashed and dot dashed lines). Other (irrelevant) bands are plotted by gray. 
    (Left) Fit for three hopping parameters $(t_{1.0},t_{0.5},t_d)$ within a conventional unit cell up to distance $R^2=a^2$. 
    Targeting the fit to exactly reproduce $m_t,m_l,k_1$ gives the values reported in Table~\ref{tab:fitparams}. The
    left figure corresponds to the third column of Table~\ref{tab:fitparams}. (Right) 
    Least square fit giving four hopping parameters $(t_{1.0},t_{0.5},t_d,t_{1.5})$ remedies the
    nonphysical two-band minima at the $\Gamma$ point.}
    \label{fig:threehop}
\end{figure}

Our real-space effective tight-binding construction also reproduces the topological nodal-line degeneracy along the $XW$ lines~\cite{Shtyk2020}, 
which is associated with the Dirac nature of the model (see Fig.~\ref{fig:threehop} and Fig.~\ref{fig:SiBands}). 
The $\tau_2$ term in Eq.~\eqref{eq:HXac}, which retains the same form in the valleyor basis, vanishes identically along the $XW$ lines, 
defined by $k_x=0$ and $k_y=0$. Therefore our minimal model reproduces the topological nodal line feature as 
degeneracy on $XW$ lines. 
However, the present two-band model underestimates the coupling constant $\kappa$ associated 
with the topological nodal-line term. Using the above estimate of $t_d$, we obtain 
$\kappa_{ac}=t_da^2/4=-2.04$ eV$\cdot$\AA$^2=-0.48\times \hbar^2/(2m_l)$ within our four parameter $ac$-orbital model.

Renormalization due to the other bands in an $sp^3s^*$ tight-binding model gives $\kappa_{sp^3s^*}=1.636\times \hbar^2/(2m_l)$~\cite{Shtyk2020}, 
which is nearly four times larger than the value obtained in the present minimal model, where only a single hopping parameter $t_d$ between 
the $ac$ sublattices is considered.~\footnote{
Including additional orbitals, as in the $sp^3d^5s^*$ model~\cite{Jancu1998,Niquet2009}, can further refine the numerical value reported in 
Ref.~\cite{Shtyk2020}, yielding $\kappa=-28.9$ eV$\AA^2$.}
This issue could be addressed by introducing an additional hopping parameter $t'_d$ connecting appropriately chosen sites on the 
opposite sublattice and refitting the model. The additional parameter would also provide further flexibility in improving the value of 
the topological nodal-line coupling.

Nevertheless, since the topological nodal-line feature lies at an energy $E_1\sim 134$ meV above the conduction-band minima, it can influence 
spin-qubit properties only when the quantum dot is sufficiently small for its harmonic-oscillator energy scale to become comparable to $E_1$. 
Equivalently, this regime is reached when the transverse quantum-dot confinement length becomes only a few times the so-called long-wiggle 
wavelength, $2\pi/k_1$~\cite{Losert2023}.~\footnote{Our ongoing investigation indicates that the topological nodal-line feature may become 
relevant for small quantum dots, with characteristic sizes of approximately $8$ nm, at magnetic fields of $\sim 1$ T.}
Even without optimizing the model to reproduce the precise value of $\kappa$, our local two-band model remains useful for quantitative 
investigations of silicon valleys and their response to strain~\cite{Windbacher2010}. In bulk Si and in large quantum dots, the nodal-line 
coupling $\kappa$ has a more limited effect: it induces fourfold warping terms proportional to $k_x^2k_y^2$, which arise from expanding 
the lower-band energy of the two-valley $k\cdot p$ model about finite $k_z=k_1$.

\subsection{Momentum-Selective Band Engineering Inspired by Wilson's Trick}
A more serious limitation of the three-parameter model, characterized by the hopping amplitudes $(t_{0.5},t_{1.0},t_d)$, 
is its restricted range of validity around the $X$ point and valley minima. Although constructed to capture the symmetry properties and 
band structure near $X$, the model remains accurate only over a relatively narrow region extending slightly beyond the 
conduction-band minima. In particular, as shown in the left panel of Fig.~\ref{fig:threehop}, the two bands associated with the two valleys 
of the model, represented by black dashed and dot-dashed lines, deviate substantially from the conduction bands of the 20-band model, 
shown in red and green. After reproducing the shallow minima near $X$, the three-parameter model exhibits a pronounced 
spurious minimum at the $\Gamma$ point, with a depth of approximately $6$ eV, which extends below and crosses the gray valence bands.

To remedy this deficiency, we draw inspiration from Wilson's method of formulating fermions on a lattice. Wilson's mass term was 
introduced to address the fermion-doubling problem that arises when Dirac fermions are placed on a lattice~\cite{Ginsparg1982}. 
The underlying idea is to modify the band structure in such a way as to selectively gap out unwanted Dirac points~\cite{Bernevig2006,Qi2006}, 
while leaving the rest of the Brillouin zone largely unaffected. Inspired by this approach, we seek a correction to the band structure 
that reverses the signs of the effective masses of both black bands at the $\Gamma$ point. To achieve this, the correction must 
selectively modify states in the vicinity of $\Gamma$ while leaving the band structure near $X$ essentially unchanged. 
One possible choice is a term of the form
\begin{equation*}
    A \sum_{\mathbf{G}}\exp\left(-|\mathbf{k}-\mathbf{G}|^2/\xi^2 \right),
\end{equation*}
where $A$ and $\xi$ are two fitting parameters, and the sum over reciprocal lattice vectors $\mathbf G$ ensures periodicity in reciprocal space.

Fitting the above expression to the reference band structure, with $A$ and $\xi$ as free parameters, 
yields $\xi\sim 0.35-0.5$ in units of $2\pi/a$, depending on the cutoff range retained in the Fourier transformation of the correction term.
Fourier transforming the resulting correction to real space gives a tight-binding model with only slightly 
longer-range hopping than the three-parameter model shown in Fig.~\ref{fig:threehop}. In particular, the Fourier-transformed hopping 
amplitudes decay rapidly with distance and become negligible beyond $R^2\sim 1.5a^2-2.5a^2$. We therefore retain only hopping terms 
up to $R^2=1.5a^2$. Remarkably, introducing the single additional parameter $t_{1.5}$ is sufficient to reduce the root-mean-square 
deviation from the reference 20-band model to $56$ meV. As shown in Fig.~\ref{fig:threehop}, this correction eliminates the spurious 
feature around the $\Gamma$ point. The agreement can be further improved by including additional hopping parameters $t_{\lambda}$ 
with $\lambda=2.0, 2.5$, and so on. The contribution associated with $t_{1.5}$ is given by the third line of Eq.~\eqref{eq:HXac}.
With the new $t_{1.5}$ term included, one can refit the four hopping parameters $(t_{0.5},t_{1.0}, t_{1.5}, t_d)$
given in the last column of Table~\ref{tab:fitparams}. The rms values of the energy deviation are not significantly 
improved by considering $\lambda=2.0$. So we choose to cut off at $\lambda=1.5$.
In the next section, we show that including hopping processes up to $R^2=1.5a^2$ is sufficient to reproduce a previously 
overlooked effect of shear strain, which points to the potentially significant role of strain-gradient contributions.

\section{Incorporation of Strain into the Minimal Two-Valley Model}
\label{sec:straineffect}
At this stage, we have established a minimal local model for a pair of silicon valleys that faithfully captures the symmetry 
properties of the pristine silicon bands and reproduces the realistic $20$-band reference band structure reasonably well using only four 
parameters, $t_{0.5}$, $t_{1.0}$, $t_{1.5}$, and $t_d$. To make this model suitable for qubit applications, the next natural step 
is to develop a quantitative prescription for incorporating strain effects into its framework.

Our procedure consists of three steps: 
\begin{enumerate}
\item We first use the $k\cdot p$ theory around the $X$ point to obtain analytical expressions 
for the coupling of strain to the silicon valley states. 
\item We then fit the $20$-band tight-binding model of 
Niquet et al.~\cite{Niquet2009} to quantify the strain-coupling constants in the different channels, corresponding to the valley 
Pauli matrices $\tau_\mu$, with $\mu=0\ldots 3$. Other electronic-structure methods, as well as experimental data, can also be used 
to estimate the deformation coupling constants.
\item  Having established the excellent agreement between the strain response 
of the $20$-band model and the $k\cdot p$ predictions, we relate the resulting $k\cdot p$ coupling parameters to strain-induced 
modifications $\delta_{\lambda}$ of the hopping amplitudes $t_{\lambda}$, where $\lambda=0.5,1.0,1.5,d$.
\end{enumerate}

Before addressing these three steps, we first demonstrate another aspect of the fidelity of our real-space two-band representation: 
the correspondence between the minimal coupling of strain effects and the associated modifications $\delta_{\lambda}$ of the 
hopping amplitudes. We begin by establishing this correspondence.

\begin{figure}[bt]
    \centering
    \includegraphics[width=0.7\linewidth]{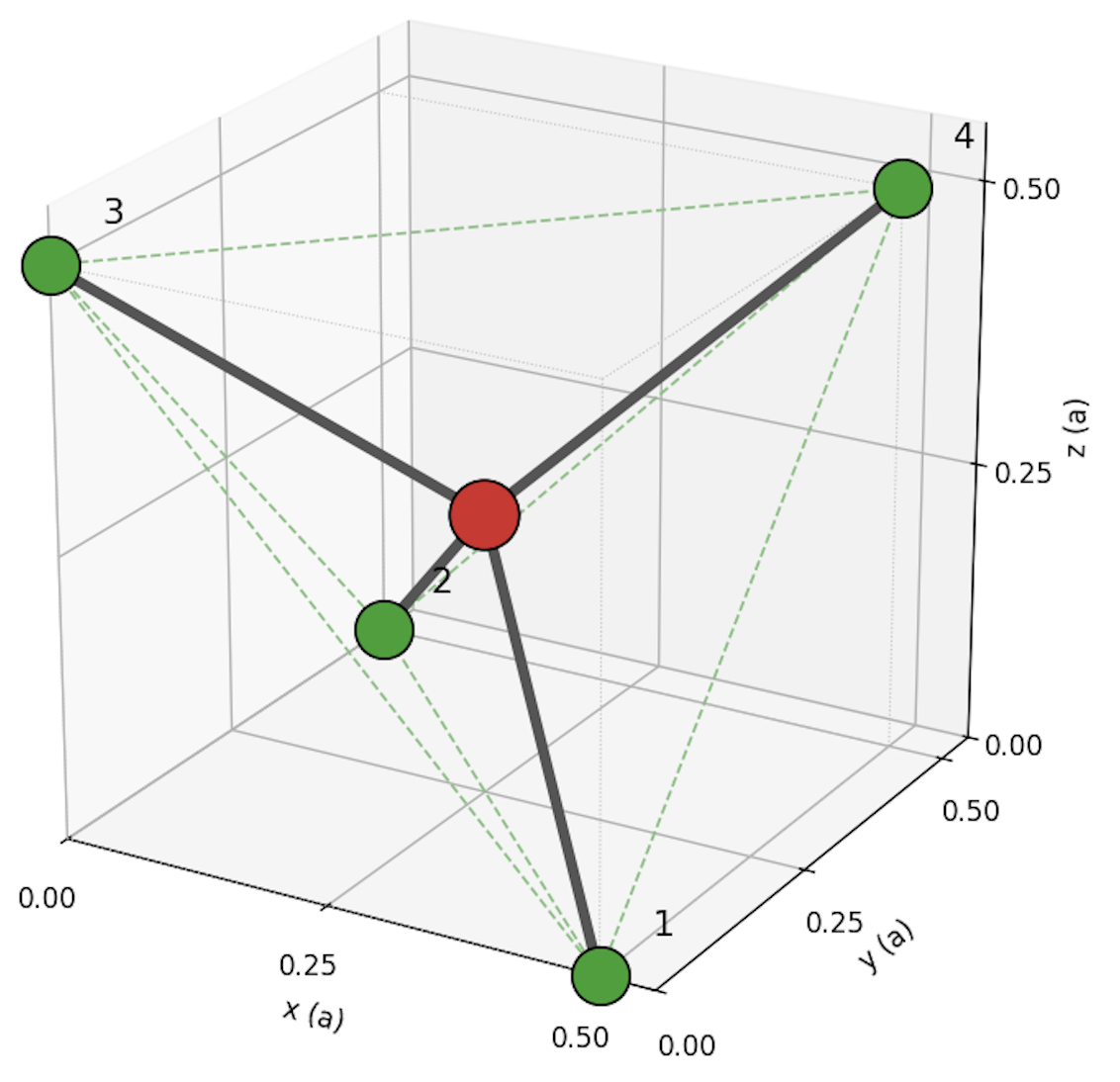}
    \caption{Effect of shear strain on the inter-sublattice hopping $t_d$: The shear strain $\varepsilon_{xy}$ reduces the 
    bonding angles between the $a$-site orbitals 3 and 4 and the central $c$-type orbital, thereby shortening the corresponding 
    bond lengths and increasing the hopping amplitude by $\delta_d^a$. Conversely, the distortion increases the separation between 
    orbitals 1 and 2 and modifies their bonding angles in the opposite manner, resulting in a reduction of the hopping amplitude 
    by $\delta_d^a$. These opposite changes, $\pm\delta_d^a$, follow a d-wave pattern and ensure that the resulting hopping 
    modulation transforms according to $\varepsilon_{xy}$. A symmetric modification of the hopping amplitude, $\delta_d^s$, 
    affecting all four orbitals equally, can arise from the diagonal strain components $\varepsilon_{ii}$, with $i=1,2,3$.}
    \label{fig:distortion}
\end{figure}

\subsection{Strain Dependence of the Inter-Sublattice Hopping $t_d$}
To illustrate the symmetry-faithfullness of our model, we consider the effect of strain on the inter-sublattice hopping $t_d$, 
which defines the displacement $k_1$ of the pair of valley minima from the central $X$ point. The most general strain-induced 
modification of the hopping amplitudes associated with the tetrahedral coordination shown in Fig.~\ref{fig:distortion} can be written 
as $t_d\to t_d+\delta_d^s\pm\delta_d^a$. Here, $\delta_d^s$ denotes the symmetric component of the hopping modification, which affects 
the top sites 3 and 4 and the bottom sites 1 and 2 equally, whereas $\delta_d^a$ denotes the antisymmetric component, 
which acts with opposite signs on the two pairs of sites shown in the figure.  

To understand the origin of the antisymmetric contribution $\pm\delta_d^a$, consider the effect of the shear strain $\varepsilon_{xy}$
that is the main focus of this paper.  
As illustrated in Fig.~\ref{fig:distortion}, this distortion brings sites 3 and 4 closer together while increasing the separation 
between sites 1 and 2. Consequently, the hopping processes associated with the Bloch phase factor $\exp(ik_za/4)$ are modified by 
$+\delta_d^a$, whereas those associated with $\exp(-ik_za/4)$ acquire a modification of $-\delta_d^a$. The symmetric component 
$\delta_d^s$ transforms as a scalar belonging to the $M_1$ irreducible representation and can therefore arise only from the diagonal 
strain components $\varepsilon_{xx}$, $\varepsilon_{yy}$, and $\varepsilon_{zz}$. In contrast, $\delta_d^a$ changes sign under a 
$\pi/2$ rotation about the $z$ axis, exhibiting a d-wave-like symmetry. It therefore transforms in the same way as 
$\varepsilon_{xy}$, which belongs to the $M_4$ irreducible representation~\cite{Jafari2026}.

Consequently, within the two-band model, one class of perturbative terms induced by the shear strain $\varepsilon_{xy}$ has 
the same functional form as the last lien of Eq.~\eqref{eq:HXac}, with $t_d$ replaced by $\delta_d^s$. The terms associated with 
the antisymmetric component $\delta_d^a$, on the other hand, acquire opposite signs and involve different combinations of 
the phase factors $\exp(\pm ik_za/4)$. 
More specifically, each term proportional to $t_d\cos(k_za/4)$ gives rise to two corresponding strain-induced terms: 
$\delta_d^s\cos(k_za/4)$ and $i\delta_d^a\sin(k_za/4)$. Similarly, each term proportional to $it_d\sin(k_za/4)$ gives rise 
to $i\delta_d^s\sin(k_za/4)$ and $\delta_d^a\cos(k_za/4)$.

Implementing this on Eq.~\eqref{eq:HXac}, combining the resulting contributions, collecting terms proportional to 
$\tau_1$ and $\tau_2$, and performing the transformation $\tau_1\to\tau_3$, we obtain the strain perturbation in the valleyor basis:
\begin{widetext}
\begin{eqnarray}
    \delta H^{X}_{d}=&&-4\cos(k_za/4)\left[\delta^s_d\sin(k_xa/4)\sin(k_ya/4)-\delta_d^a\cos(k_xa/4)\cos(k_ya/4)\right]\tau_2
    ~~~~(\mbox{valleyor basis})\nonumber\\
    &&-\sin(k_za/4)\left[\delta^s_d\cos(k_xa/4)\cos(k_ya/4)-\delta^a_d\sin(k_xa/4)\sin(k_ya/4)\right]\tau_3.
\end{eqnarray}
Expanding about the $X$ point to first order in momentum yields 
\end{widetext}
\begin{eqnarray}
    \delta H^{X}_{d}= && +4\delta^a_d \tau_2-k_z\frac{a}{4}\delta^s_d ~\tau_3~~~~(\mbox{valleyor basis}).
    \label{eq:minimalstrain}
\end{eqnarray}
In the first term, $\tau_2$ transforms according to the $M_4$ irreducible representation of the space group at the 
$X$ point~\cite{Jafari2026}. Accordingly, as expected from symmetry, $\delta_d^a$ must also transform according to $M_4$ and 
hence be proportional to the shear strain $\varepsilon_{xy}$. With this identification, the corresponding term in our local model 
faithfully reproduces the well-known strain-induced term that lifts the degeneracy of the silicon valley states at the $X$ point, 
introducing an energy scale $V_s$. Specifically, this contribution takes the form $V_s\tau_2=C_1\varepsilon_{xy}\tau_2$~\cite{Windbacher2010,Sverdlov2008,Jafari2026,Steinschuld-Nonperturbative,Hensel1965}, 
where $C_1$ is the corresponding deformation potential.
The second term, which is proportional to $k_z\tau_3$, describes the isotropic strain-induced modification of the bare valley 
displacement $k_1$ from the $X$ point, as can be seen by comparing it with the first term of Eq.~\eqref{eq:tnl}. 
This contribution is also correctly captured by our model from the symmetry perspective: both $k_z$ and $\tau_3$ transform 
according to the $M'_3$ irreducible representation, so their product is invariant. Consequently, $\delta_d^s$ must transform 
according to the $M_1$ irreducible representation~\cite{Jafari2026}. It can therefore arise from any of the diagonal strain 
components $\varepsilon_{xx}$, $\varepsilon_{yy}$, or $\varepsilon_{zz}$~\cite{Jafari2026}.

As a further demonstration of the symmetry completeness of our local two-valley model, we note that, at second order in the 
Taylor expansion, the $\tau_2$ channel can also acquire a correction to the topological nodal-line term, corresponding to 
the second term in Eq.~\eqref{eq:tnl}. We neglect this contribution here. As can be seen, all the terms that 
naturally emerge from our local model are consistent with the products of irreducible representations governing the $k\cdot p$ 
expansion about the $X$ point~\cite{Jafari2026}. This correspondence allows us to identify: 
\begin{align}
      &4\delta^a_d=V_s=C_1\varepsilon_{xy}\label{eq:correspondence1}\\
      &-\frac{a}{4}\delta_d^s=\frac{\hbar \delta k_1}{m_l}= C_{2} \varepsilon_{ii}
      \label{eq:correspondence2}
\end{align}
where $C_1$ and $C_2$ are the corresponding deformation potentials. Eqs.~\eqref{eq:correspondence1} and~\eqref{eq:correspondence2} 
establish a correspondence between the parameters of our model and deformation potentials that can be obtained from more accurate 
band-structure calculations or fit to experimental data. We will proceed by 
extracting the constants in the right-hand sides of these equations by comparison with a $20$-band tight-binding method~\cite{Niquet2009}. 
The resulting deformation potentials then directly determine 
the strain-induced response of the hopping parameters. This procedure demonstrated for the hopping parameter $t_d$, can be applied 
to any of the hopping amplitudes $t_\lambda$, with $\lambda=0.5,1.0,1.5$, allowing the corresponding derivatives 
$\partial t_\lambda/\partial\varepsilon_{ij}$ to be determined quantitatively.

\subsection{Effective Mass Renormalization from the Shear Strain}
To demonstrate the capabilities of our two-band model, we focus here exclusively on the shear strain $\varepsilon_{xy}$ and 
examine its effect on the other hopping amplitudes $t_{\lambda}$, with $\lambda=0.5,1.0,1.5$.
We first consider the hopping amplitude $t_{1.0}$, which describes hopping along the cube edges. 
To leading order, the shear strain $\varepsilon_{xy}$ does not modify these bonds and therefore leaves $t_{1.0}$ unchanged.

We next consider the shear strain-induced modifications of the face-centered hopping amplitude $t_{0.5}$. 
As illustrated in the right panel of Fig.~\ref{fig:abLattice}, the bonds connecting the face-centered sites in the $z=0$ plane 
are stretched along the $\pm(1,1,0)/2$ directions 
and shortened along the $\pm(1,\bar{1},0)/2$ directions. Consequently, the four hopping amplitudes acquire an anisotropic component, 
which we denote by $\delta_{0.5}^a$. 
Neglecting the isotropic contribution that is identical for all four neighbors,
and retaining only the anisotropic component to focus on the shear strain only, the corresponding form factor is
\begin{equation}
   -2\delta_{0.5}^a\left(\cos\left(\frac{k_x+k_y}{2}a\right)-\cos\left(\frac{k_x-k_y}{2}a\right)\right),
   \label{eq:formm}
\end{equation}
which gives the following $\delta H^X_{0.5}$:
\begin{eqnarray}
   \delta H^X_{0.5}&=&4\delta_{0.5}^a\sin\left(\frac{k_xa}{2}\right)\sin\left(\frac{k_ya}{2}\right)\tau_0\nonumber\\
   &\to& \delta_{0.5}^aa^2k_xk_y\tau_0.
    \label{eq:dH0}
\end{eqnarray}
Here, we have used the fact that shifting the momentum-space origin to the $X$ point leaves the above expression unchanged, 
since it has no $k_z$ dependence. Moreover, the transformation to the valleyor basis does not modify this contribution, 
as it is proportional to $\tau_0$ part of the $\ket{a},\ket{c}$ orbitals, and therefore acts identically on both sublattices.
The subscript $m_t$ serves as a reminder that, in the $k\cdot p$ limit, the above term combines with the parabolic 
contribution proportional to $k_x^2+k_y^2$ and thereby renormalizes the transverse effective mass $m_t$. 

In analogy with Eq.~\eqref{eq:HXac}, including the longer-range face-centered neighbors in the $z=\pm a$ planes amounts to making 
the following replacement in Eq.~\eqref{eq:dH0}:
\begin{equation}
    \delta_{0.5}^a\to \delta_{0.5}^a+2\delta_{1.5}^a\cos(k_za)\approx \delta_{0.5}^a\to \delta_{0.5}^a+2\delta_{1.5}^a.
    \label{eq:delta0515}
\end{equation}
We therefore obtain the following expression for the shear-strain-induced variation of the transverse effective mass:
\begin{equation}
   \delta H^X_{m_t}=\left(\delta^a_{0.5}+2\delta^a_{1.5}\right)a^2 k_x k_y \tau_0\equiv C_ta^2\varepsilon_{xy} k_xk_y\tau_0,
   \label{eq:mtexy}
\end{equation}
where we have introduced a deformation mass parameter $C_t$. 
Comparison with the 20-band model allows us to extract the deformation parameter $C_t$ in the $k\cdot p$ limit. Our objective is to 
use the shear-strain dependence of the transverse effective masses $m_t$, as obtained from the 20-band model, to determine the deformation potentials. 
However, this procedure alone constrains only the combination $\delta_{0.5}^a+2\delta_{1.5}^a$, rather than determining the two strain responses 
independently. An additional quantity is therefore needed to fully specify them.
The next-to-leading-order term in Eq.~\eqref{eq:delta0515} is
\begin{equation}
   -\delta^a_{1.5}a^2 k_z^2\equiv C_la^2\varepsilon_{xy}k_z^2 \to \delta^a_{1.5}\equiv -C_l\varepsilon_{xy}, \label{eq:mlexy}
\end{equation}
Here, we have introduced a deformation parameter $C_l$ to quantify the variation of the longitudinal effective mass. This term accounts for one 
contribution to the shear-strain-induced renormalization of $m_l$. An additional contribution is contained in Eq.~\eqref{eq:uterm}, where the 
deformation parameters $\lambda_1$ ($C_1$) and $\lambda_u$ ($C_u$) also contribute to the shear-strain-induced variation of the effective mass.
We will discuss all contributioins together in the next section. 
Comparing this contribution with the 
corresponding results obtained using other methods allows us to determine $\delta^a_{1.5}$. Once $\delta^a_{1.5}$ is fixed in this way, 
the shear-strain dependence of $m_t$  determines $\delta^a_{0.5}$.

\subsection{Effect of Shear Strain on the Shift of $k_1$}
At this stage, an important consequence of constructing the effective $\ket{a}$ and $\ket{c}$ orbitals from different linear combinations of 
the even and odd components, $\Delta_1$ and $\Delta_{2'}$, becomes apparent. Although the anion and cation sublattices are geometrically 
identical FCC lattices, the $\Delta_{2'}$ component contributes differently to the hopping amplitudes under shear strain because of its sign-alternating 
lobes.~\footnote{As discussed in Appendix~\ref{sec:preciseorbitals}, the odd-parity character of $\Delta_{2'}$ is more precisely represented by the 
mixed $d_{xy}$-like and $p_z$-like character of the atomic orbitals on the physical Si lattice.}
In particular, under an applied shear strain $\varepsilon_{xy}$, despite that the intersite distances and bond directions change 
identically on the two sublattices, the distance dependence of the hopping amplitudes, $dt_{\lambda}/dR$ with $\lambda=0.5,1.5$, 
differs between them: For the $\Delta_1$ component, all lobes have the same sign, so the overlaps associated with shortened bonds 
add constructively, resulting in a smooth decay of $t_{\lambda}$ with increasing distance. In contrast, the lobes of the 
$\Delta_{2'}$ orbital alternate in sign, \textit{defining $dt_{\lambda}/dR$ by result of competing overlap contributions}. 

The above physical argument can be complemented by the following simple mathematical argument. As discussed below Eq.~\eqref{eq:aaeqcc}, 
shear strain $\varepsilon_{xy}$ breaks the $C_{2x}$ symmetry that enforces the equality $H_{aa}=H_{cc}$ of the diagonal matrix elements in pristine silicon. 
This equality is responsible for the corresponding contribution in the $\tau_0$ channel of Eq.~\eqref{eq:HXac}. In the presence of shear strain, 
the relation $\ket{c}=C_{2x}\ket{a}$ no longer holds, and therefore $\delta H_{aa}\ne\delta H_{cc}$. This difference gives rise to a contribution in the $\tau_3$ channel 
from hoppings within the same sublattice.
Thus, in addition to the contribution in the $\tau_0$ channel given in Eq.~\eqref{eq:dH0}, shear strain produces a second contribution in the $\tau_3$ channel. 
Microscopically, this contribution originates from the cross terms involving the cross-$\Delta$ interaction between $\Delta_1$ and $\Delta_{2'}$ components 
in the overlap between orbitals on the same sublattice (e.g., the $a$ sublattice). Upon transforming to the valleyor basis, where $\tau_3\to -\tau_1$, 
this contribution appears in the $\tau_1$ channel. We denote its amplitude by $\bar\delta_{1.5}^a$.

The $\tau_0$ contribution, arising from the corrections $\delta_{0.5}^a$ and $\delta^a_{1.5}$, describe the strain-induced renormalization of the 
effective mass. By comparing this response with the 20-band model, we can determine $\delta_{0.5}^a$ and $\delta^a_{1.5}$. 
The contribution proportional to $\bar\delta_{1.5}^a$, on the other hand, gives rise to a particularly interesting form factor, further necessitating 
the inclusion of longer-range hopping to face centered neighbors at $R^2=1.5a^2$. Specifically, in the $ac$ basis we obtain
\begin{equation}
   4i\bar\delta_{1.5}^a\left[\cos\left(\frac{k_x+k_y}{2}a\right)+\cos\left(\frac{k_x-k_y}{2}a\right)\right]\sin(k_za)\tau_3.
   \label{eq:formp}
\end{equation}
It is important to note that the difference in sign between the two cosine functions in Eq.~\eqref{eq:formm}, associated with the $\pm(1,1,0)/2$ and 
$\pm(1,\bar{1},0)/2$ directions, and the corresponding cosine functions in Eq.~\eqref{eq:formp} originates from the additional minus sign associated with 
the $d$-wave-like character of the $\Delta_{2'}$ component of the $\ket{a}$ and $\ket{c}$ states when lobes of opposite signs face one another. 
In the absence of shear strain, the underlying $C_{2x}$ symmetry ensures that these terms contribute equally to the $aa$ and $cc$ matrix elements. 
By contrast, the $C_{2x}$-breaking shear strain $\varepsilon_{xy}$ couples the odd components within the $\ket{a}$ states differently from those within the $\ket{c}$ states.
The same sign reversal between opposing lobes converts the factor $2\cos(k_za)$, which would otherwise arise 
from the face-centered neighbors in the $z=\pm a$ planes, into $2i\sin(k_za)$.
As we can see immediately, this contribution reproduces an additional symmetry-allowed term in the $k\cdot p$ limit.
Shifting the origin to the $X$ point by $k_z\to k_z-2\pi/a$ and transforming Eq.~\eqref{eq:formp} to the valleyor basis, 
$\tau_3\to -\tau_1$ followed by Taylor expansion gives
\begin{equation}
    \delta H^X_{u} =-8i\bar\delta^a_{1.5}a k_z\tau_1 \equiv C_u \varepsilon_{xy}\hbar k_z \tau_1,
    \label{eq:Cu}
\end{equation}
where the right-hand side uses the proportionality $\bar\delta^a_{1.5}\propto i\varepsilon_{xy}$ and introduces a new deformation constant $C_u$ 
with dimensions of velocity. Since $\tau_2$ and $\tau_1 k_z$ transform according to the same irreducible representation, $M_4$~\cite{YuCardona2010,Jafari2026}, 
the right-hand side is not only consistent with the $\sim \varepsilon_{xy}\tau_2$ term arising from Eq.~\eqref{eq:minimalstrain}, but is also required to 
treat the $\tau_1$ and $\tau_2$ channels on equal footing. In a different context, a similar symmetry correspondence between $\tau_2$ and $E_z\tau_1$ 
within the double space group of the $X$ point is responsible for the emergence of a Dresselhaus spin-orbit coupling in the $\tau_2$ channel that does not 
depend on $E_z$~\cite{Steinschuld-SOV}.
The $\sin(k_za)$ term in Eq.~\eqref{eq:formp}, and the resulting $k_z$ term in Eq.~\eqref{eq:Cu}, would not arise without including the 
additional face-centered neighbors in the $z=\pm a$ planes. This further underscores the necessity of the $t_{1.5}$ hopping terms in a minimal model 
that treats the $\tau_1$ and $\tau_2$ channels on equal footing.

The fact that the deformation in Eq.~\eqref{eq:Cu} is characterized by a velocity scale $C_u$, rather than an energy scale, already suggests that this 
strain-induced effect is not a scalar deformation potential, but instead has the character of a vector potential. This interpretation is further supported 
by the fact that the modification $\bar\delta^a_{1.5}$ must be inherently complex in order to satisfy $\bar\delta^a_{1.5}\propto iC_u\varepsilon_{xy}$.
Indeed, a complex strain-induced correction to otherwise real hopping amplitudes generates phase factors that can be interpreted as strain-induced 
Peierls phases and expressed in terms of the corresponding gauge fields.
A detailed exploration of this direction will be presented in a forthcoming publication.

\section{Quantitative effect of the shear strain $\varepsilon_{xy}$ in two-valley model}
\label{sec:shearstrain}
Equation~\eqref{eq:minimalstrain}, together with the identification in Eq.~\eqref{eq:correspondence1}, provides a minimal-coupling 
prescription for incorporating shear strain into the inter-sublattice hopping amplitude $t_d$. Combined with the less familiar effect 
described by Eq.~\eqref{eq:Cu}, which captures the nontrivial influence of $\varepsilon_{xy}$ on $t_{1.5}$, this prescription 
allows us to determine the corresponding deformation parameters $C_1$ and $C_u$. 
To illustrate this, we consider the effect of $\varepsilon_{xy}$ on the longitudinal part of the Hamiltonian:
\begin{equation}
    H^X_{z}=\frac{\hbar^2k_z^2}{2m_l}\tau_0+\frac{\hbar k_1}{m_l}\hbar k_z\tau_3+C_1\varepsilon_{xy}\tau_2
    +C_{u}\varepsilon_{xy}\hbar k_z \tau_1.
    \label{eq:Hzstrain}
\end{equation}
Here, the $C_1$ term is the deformation-potential contribution~\cite{Hensel1965,Steinschuld-Nonperturbative,Sverdlov2008,Windbacher2010}, 
which lifts the twofold degeneracy at the $X$ point and has dimensions of energy. The parameter $C_u$, in contrast, characterizes 
the additional strain-induced coupling and has dimensions of velocity.

\subsection{Computation of $\delta^a_d$ from the Deformation Potential at $X$}
\begin{figure} [t]
    \centering
    \includegraphics[width=0.99\linewidth]{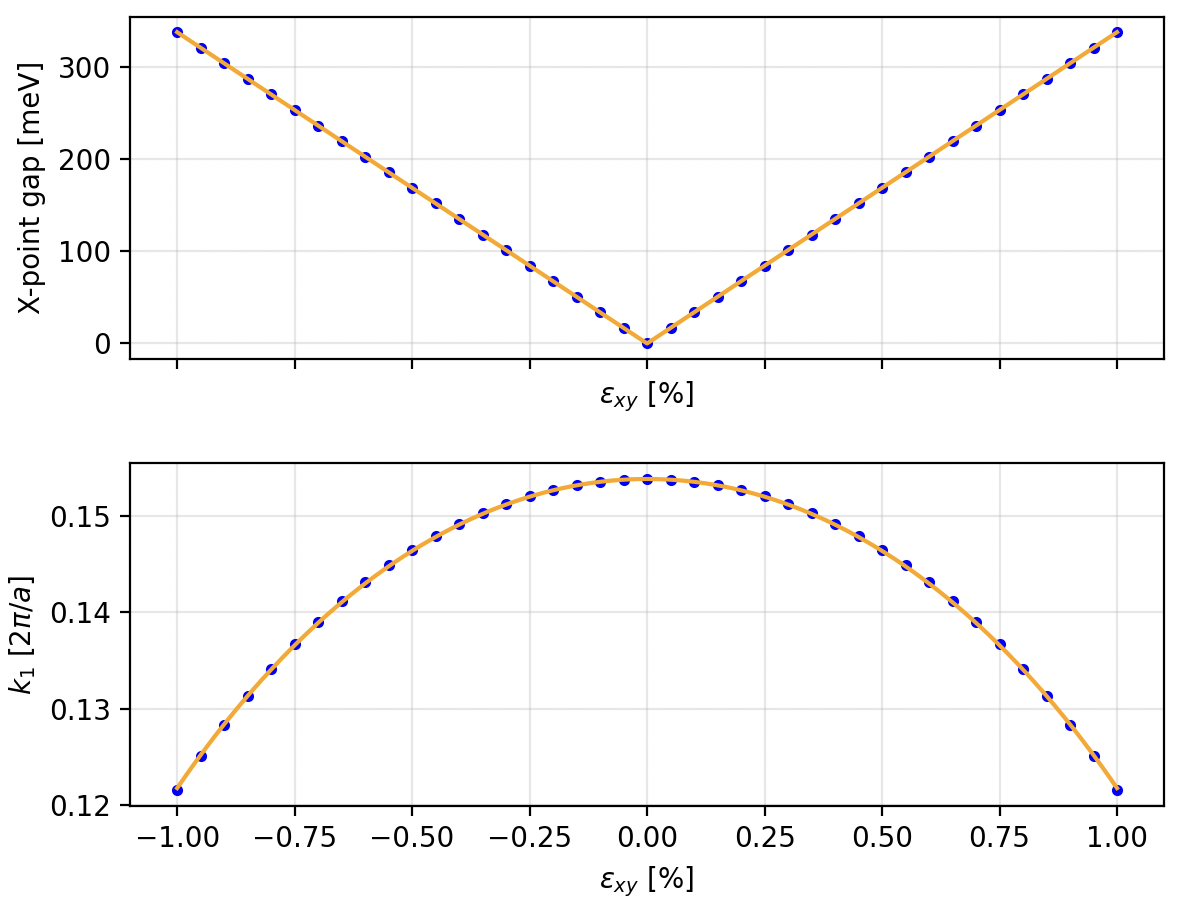}
    \caption{Linear dependence of the gap opening at the $X$ point (top) and off-set $k_1$ of the conduction band minima
    from the $X$ point (bottom) based on Niquet \textit{et al.}~\cite{Niquet2009}. The linear shape of the gap parameter agrees
    with formula~\eqref{eq:gap} when $C_1=16.89$ eV. }
    \label{fig:DeformPot}
\end{figure}

To quantify the deformation potential $C_1$ and the associated hopping modification $\delta_d^a$, as well as the deformation 
velocity $C_u$ and the corresponding hopping modification $\bar\delta_{1.5}^a$ in Eq.~\eqref{eq:Cu}, we apply a pure 
shear strain $\varepsilon_{xy}$ to the $20$-band model~\cite{Niquet2009}. This strain lifts the twofold degeneracy at the $X$ point 
and induces a shift in the displacement $k_1$ of the conduction-band minima from $X$. These two effects are shown by the blue points 
in the top and bottom panels of Fig.~\ref{fig:DeformPot}, respectively.

To analyze the data, we express the relevant quantities in natural units and introduce dimensionless coupling constants. 
Specifically, we use the energy scale $E_1=\hbar^2k_1^2/(2m_l)$, corresponding to the $k\cdot p$ energy difference between the $X$ point 
and the conduction-band minimum, as the natural energy scale for the Hamiltonian~\eqref{eq:Hzstrain}. Introducing the 
dimensionless momentum $q_z$ and the coupling constants $\lambda_1$ and $\lambda_u$, associated with $C_1$ and $C_{u}$, 
respectively, we rewrite:
\begin{eqnarray}
    H^X_{z}=2E_1\left[\frac{q_z^2}{2}\tau_0+q_z\tau_3+\lambda_1\varepsilon_{xy}\tau_2
    +\lambda_u q_z \varepsilon_{xy}\tau_1\right],\label{eq:uterm}
\end{eqnarray}
where the dimensionless quantities are defined as
\begin{equation}
    q_z=\frac{k_z}{k_1},~\lambda_1=\frac{C_1}{2E_1},~\lambda_u=\frac{m_lC_u}{\hbar k_1}.
    \label{eq:dimless}
\end{equation}

In the limit $q_z=0$, the Hamiltonian~\eqref{eq:Hzstrain} yields a gap at the $X$ point,
\begin{equation}
   E_{\rm gap}=2V_s=2C_1\varepsilon_{xy}\label{eq:gap}
\end{equation}
which originates from the $\lambda_1$ (or equivalently $C_1$) coupling~\cite{Hensel1965}. This relation provides a basis for a linear fit to the calculated gap as a function of $\varepsilon_{xy}$. The orange line in the top panel of Fig.~\ref{fig:DeformPot} shows this linear fit, yielding $\lambda_1=63.01$, or equivalently, $C_1=16.89$ eV. This result is in close agreement with the experimentally measured value of \(17.2\pm0.8~\mathrm{eV}\) reported in Ref.~\cite{Laude1971}. The corresponding strain-induced modification of the diagonal hopping amplitude is 
\begin{equation}
   \delta_d^a=4.22\mbox{ eV}\varepsilon_{xy}.
   \label{eq:deltaad.eqn}
\end{equation}
This means that each $1\%$ of shear strain $\varepsilon_{xy}$ increases the hopping amplitude $t_d$ by $42.2$ meV. This is the most pronounced 
effect of shear strain on the hopping parameters, although it manifests itself at the $X$ point and may also have implications for the band 
structure of silicon away from $X$~\cite{Steinschuld-Nonperturbative}.
This expression is particularly useful for simulating the effects of spatially varying strain $\varepsilon_{xy}(\mathbf{r})$ in realistic device geometries.

\subsection{Computation of $\bar\delta^a_{1.5}$ from Deformation Velocity}
We now turn to the bottom panel of Fig.~\ref{fig:DeformPot}, which shows the dependence of $k_1$ on the shear strain $\varepsilon_{xy}$. 
The blue points represent the results of the 20-band tight-binding calculations based on the parametrization of Niquet et al.~\cite{Niquet2009}. 
To analyze these data, we first use the tight-binding value $k_1=0.1583\times 2\pi/a$~\cite{Niquet2009}, which, through Eq.~\eqref{eq:uterm}, 
gives $E_1=134.03$ meV. Combining this value with the fitted deformation potential $C_1=16.89$ eV obtained from the top panel of 
Fig.~\ref{fig:DeformPot} yields $\lambda_1=63.01$.
To determine the deformation parameter $\lambda_u$, or equivalently $C_u$, we follow the approach of 
Ref.~\cite{Steinschuld-Nonperturbative} and minimize the lower energy branch of Eq.~\eqref{eq:uterm}. 
This gives the strain-dependent position of the conduction-band minimum:
\begin{eqnarray}
    q_{z,\rm min}=\frac{k_{z,\rm min}}{k_1}=
    \sqrt{(1+\lambda_u^2\varepsilon_{xy}^2)-\frac{\lambda_1^2\varepsilon^2_{xy}}{1+\lambda_u^2\varepsilon_{xy}^2}}.
    \label{eq:newfit}
\end{eqnarray}
Fitting this expression to the 20-band tight-binding results shown in the bottom panel of Fig.~\ref{fig:DeformPot} yields $\lambda_u=13.027$, 
corresponding to $C_u=2.982259\times 10^6$ m/s. The large value of $\lambda_u$ indicates that the deformation velocity $C_u$ is 
note less important than the deformation potential $C_1$. In fact the deformation velocity $C_u$ is approximately 
$13$ times the natural velocity $\hbar k_1/m_l$, which sets the velocity scale of the Dirac-like dispersion near the $X$ point. 
Thus, shear strain not only lifts the degeneracy at $X$ and shifts the conduction-band minima, but also strongly modifies the 
slope of the Dirac-like dispersion.

Combining Eqs.~\eqref{eq:Cu} and~\eqref{eq:dimless} gives
\begin{equation}
   \bar\delta^a_{1.5}=i\frac{\lambda_u}{4}\frac{\hbar^2k_1}{2m_la}\varepsilon_{xy}
   =i451.8~\mbox{meV}\varepsilon_{xy}.
\end{equation}
This result implies that a shear strain of $\varepsilon_{xy}=0.01$ induces an asymmetric modification of the hopping amplitudes to 
the $R^2=1.5a^2$ face-center neighbors in the $z=\pm a$ planes, as well as in the $x=\pm a$ and $y=\pm a$ planes by a complex amount $i4.518$ meV. 
More precisely, the hopping amplitudes to the neighbors at $(\pm 1/2,\pm 1/2,1)a$ acquire a change of $+i451.8\varepsilon_{xy}$ meV, 
whereas those to the neighbors at $(\pm 1/2,\mp 1/2,1)a$ acquire a change of $-i451.8\varepsilon_{xy}$ meV. The corresponding hopping amplitudes to 
the face-centered neighbors in the $z=-a$ plane acquire changes of the opposite sign. 
The nontrivial energy scale associated with the dimensionless coupling constant $\lambda_u=13.027$ highlights the crucial role of the second layer of 
face-centered neighbors. These neighbors are essential not only for removing the spurious minimum in the band structure shown in Fig.~\ref{fig:threehop},
but also for correctly capturing the shear-strain response through the $\tau_1$ channel, on equal footing with the $\tau_2$ channel in 
Eq.~\eqref{eq:uterm}. Thus, including neighbors at $R^2=1.5a^2$ is necessary for implementing strain-induced gauge fields in silicon within 
our minimal model.

\subsection{Computation of $\delta^a_{0.5}$ and $\delta^a_{1.5}$ from the Effective Mass}
Equations~\eqref{eq:mtexy} and~\eqref{eq:mlexy} suggest a direct shear-strain-induced modification of the effective masses $m_t$ and $m_l$. 
However, these are not the only contributions to the effective-mass renormalization. Let us begin with Eq.~\eqref{eq:mlexy} and combine it 
with the dimensionless Hamiltonian in Eq.~\eqref{eq:uterm} to obtain the longitudinal Hamiltonian $H^X_{m_l}$:
\begin{eqnarray}
    2E_1\left[(1+\lambda^a_{1.5}\varepsilon_{xy})\frac{q_z^2}{2}\tau_0+q_z\tau_3+\lambda_1\varepsilon_{xy}\tau_2
    +\lambda_u q_z \varepsilon_{xy}\tau_1\right],
    \label{eq:mlterm}
\end{eqnarray}
where we have introduced the dimensionless deformation parameter
\begin{equation}
   \lambda^a_{1.5}=\frac{C_l}{\hbar^2/(2m_la^2)},\label{eq:dimless15}
\end{equation}
with $m_l$ denoting the pristine longitudinal effective mass of silicon, i.e., its value in the absence of shear strain. 
The other dimensionless parameters are defined in Eq.~\eqref{eq:dimless}.

Defining the auxiliary variables
\begin{equation}
   \beta_{1.5}=1+\lambda^a_{1.5}\varepsilon_{xy},~
   \beta_1=(\lambda_1\varepsilon_{xy})^2,~
   \beta_u=1+(\lambda_u\varepsilon_{xy})^2
   \label{eq:aux}
\end{equation}
the lower energy branch of Eq.~\eqref{eq:mlterm} can be obtained, following the approach of Ref.~\cite{Steinschuld-SOV}, as
\begin{equation}
   \varepsilon(q)=2E_1\left[\frac{\beta_{1.5} q^2_z}{2}-\sqrt{q_z^2\beta_u+\beta_1} \right], \label{eq:lowere}
\end{equation}
with the strain-shifted valley minima located at $\pm q_1$, where
\begin{equation}
   q_1=\sqrt{\frac{\beta_u}{\beta_{1.5}^2}-\frac{\beta_1}{\beta_u}}.
\end{equation}
Taking the second derivative of Eq.~\eqref{eq:lowere} with respect to $q_z$ yields the following expression for the longitudinal effective mass:
\begin{eqnarray}
   \frac{m_l(\varepsilon_{xy})}{m_l}=\frac{\beta_u^2}{\beta_{1.5}(\beta_u^2-\beta_1\beta^2_{1.5})}
\end{eqnarray}
In the absence of the $\delta^a_{1.5}$ coupling, or equivalently when $\lambda^a_{1.5}=0$, we have $\beta_{1.5}=1$, and the above expression reduces to
\begin{equation}
   \frac{m_l(\varepsilon_{xy})}{m_l}\to \frac{\beta_u^2}{(\beta_u^2-\beta_1)}, \label{eq:mlfit}
\end{equation}
which is an even function of $\varepsilon_{xy}$. Thus, in the absence of the $\delta^a_{1.5}$ coupling, the sign of the shear strain does not 
affect the longitudinal effective mass. The $\delta^a_{1.5}$ coupling therefore accounts for the difference in the effective-mass response 
to positive and negative shear strain. Since $C_{4z}$ is {\em not} a symmetry of the Si lattice, the sign of $\varepsilon_{xy}$ is expected to matter. 
This provides yet another evidence that coupling to the $R^2=1.5a^2$ shell of neighbors is physically important and must be included.

\begin{figure}[t]
    \centering
    \includegraphics[width=1.0\linewidth]{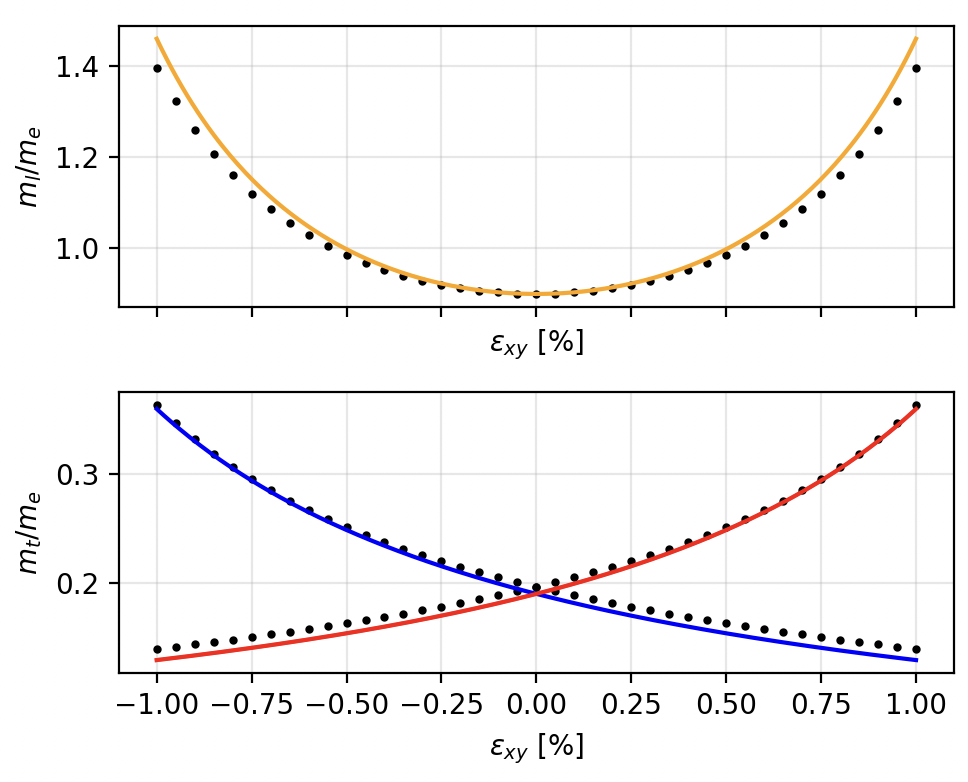}
    \caption{Variation of the longitudinal effective mass $m_l$ (top) and transverse effective mass $m_t$ (bottom) as functions of shear strain. 
    The dots represent the $20$-band results of Niquet et al.~\cite{Niquet2009}. The fitted value of the dimensionless parameter $\lambda^a_{1.5}\sim 2\times 10^{-3}$ indicates that the $R^2=1.5a^2$ neighbors make only a minor contribution to the strain-induced variation of the longitudinal effective mass. }
    \label{fig:mlmt}
\end{figure}

In Fig.~\ref{fig:mlmt}, the top panel shows the dependence of $m_l$ on the shear strain. The dots represent the results of the $20$-band 
calculations based on the model of Niquet et al.~\cite{Niquet2009}, while the orange curve shows the fit of Eq.~\eqref{eq:mlfit} to these tight-binding 
results. Owing to the denominator in the fitting expression, the fitted dimensionless parameter $\lambda^a_{1.5}$ varies within the 
range $(1.5-2.5)\times 10^{-3}$. Taking $\lambda^a_{1.5}\sim 2\times 10^{-3}$, we obtain the deformation parameter $C_l\sim 0.287\mbox{ meV}$ 
from Eq.~\eqref{eq:dimless15}. Using Eq.~\eqref{eq:mlexy}, this gives $\delta^a_{1.5}\sim -0.287\varepsilon_{xy}$ meV. Thus, even for a 
relatively large shear strain of $\varepsilon_{xy}=0.01$, the magnitude of $\delta^a_{1.5}$ is only $\sim 2.87~\mu$eV.

To determine the deformation constant $C_t$ in Eq.~\eqref{eq:mtexy}, we note that, because the valley minima occur at $k_z\ne 0$, 
the in-plane ($xy$) and longitudinal ($z$) kinematics cannot be treated independently by simply neglecting the $k_z$ dependence, as is 
often done in approximations that fully separate transverse and longitudinal dynamics. Instead, the finite value of $k_z$ must be retained, 
and the Hamiltonian must be expanded about the valley minima to correctly capture the transverse dynamics.
We therefore introduce the following additional dimensionless parameters:
\begin{eqnarray}
   &&\bar m_t=\frac{m_t}{m_l}=0.21,~~\lambda_t=\frac{C_t(ak_1)^2}{2E_1}=\frac{0.93C_t}{2E_1},\label{eq:dimlesst}\\
   &&~q_{i}=\frac{k_{i}}{k_1},~~\lambda_\kappa=\frac{\kappa}{(\hbar^2/m_l)}=-3.413,
\end{eqnarray}
where $i=x,y$.
In the $20$-band model, we use $m_t=0.19m_e$, $m_l=0.90m_e$, $\kappa=-28.9\mbox{ eV}\AA^2$, 
and the natural energy scale $E_1=134$ meV, 
corresponds to the energy offset of the Si valley minima from the $X$ point. Similar to Eq.~\eqref{eq:uterm}, the Hamiltonian, 
expressed in units of $2E_1$, can be written in terms of these dimensionless parameters as,
\begin{eqnarray}
   \frac{H^X_\perp}{2E_1}&=&\frac{q_x^2+q_y^2}{2\bar m_t}\tau_0+\lambda_t\varepsilon_{xy} q_xq_y\tau_0+\lambda_\kappa q_xq_y\tau_2\nonumber\\
   &&+\lambda_1\varepsilon_{xy}\tau_2+\sqrt{1-(\lambda_1\varepsilon_{xy})^2}~\tau_3,
   \label{eq:Hperp}
\end{eqnarray}
where the last two terms are retained from Eq.~\eqref{eq:uterm} for reasons that will become clear below.
In the final term, we have used the fact that the valley minima occur at a strain-dependent value $q_{z,\rm min}=\sqrt{1-(\lambda_1\varepsilon_{xy})^2}$, 
as follows from the $\lambda_u=0$ limit of Eq.~\eqref{eq:newfit}. The Hamiltonian above contains an additional term proportional to $\lambda_t$ 
compared with the Hamiltonian used in Ref.~\cite{Sverdlov2008}. The only unknown dimensionless parameter in Eq.~\eqref{eq:Hperp} is $\lambda_t$, 
which we determine by fitting and then use it to obtain the deformation constant $C_t$ in Eq.~\eqref{eq:mtexy}. As we will show below, reproducing 
the $20$-band results indeed requires a large value of $\lambda_t$. Computing the lower-energy branch of the Hamiltonian in Eq.~\eqref{eq:Hperp} 
and expanding it in powers of the small quantities $q_x$ and $q_y$, we obtain
\begin{equation}
   \varepsilon(q)=\frac{q_x^2+q_y^2}{2\bar m_t}+\gamma\varepsilon_{xy} q_xq_y,~~~\gamma=\left(\lambda_t-\lambda_1\lambda_\kappa\right).
\end{equation}

The appearance of the three coupling constants in the single parameter $\gamma$ governing the shear-strain response can be traced to the fact 
that both $\lambda_1$ and the topological nodal-line coupling $\lambda_\kappa$ enter the $\tau_2$ channel. Their product therefore emerges 
naturally upon expanding the lower-energy branch. A simple $\pi/4$ rotation then diagonalizes the quadratic dispersion, yielding two distinct 
transverse effective masses:
\begin{equation}
   \frac{1}{\bar m_t^\pm}=\frac{1}{\bar m_t}\pm \gamma\varepsilon_{xy} \to \frac{m^\pm_t}{m_t}=\frac{1}{1\pm\gamma \varepsilon_{xy}}.
\end{equation}
The strain dependence of the transverse effective mass obtained from the $20$-band tight-binding model is shown by the dots in the lower panel 
of Fig.~\ref{fig:mlmt}. Fitting the above expression to the two branches, $m_t^\pm$, gives $\gamma=47.269$. The fitted curves corresponding 
to the $+$ and $-$ branches are shown in blue and red, respectively. Using the numerical values of $\lambda_1$ and $\lambda_\kappa$, 
we obtain $\lambda_t=262.322$. Substituting this value into Eq.~\eqref{eq:dimlesst} yields $C_t=62.019$ eV, a remarkably large energy scale. 
The reason such a large energy scale produces a renormalization of the transverse effective mass by a factor of approximately $2$, as seen in 
Fig.~\ref{fig:mlmt}, is that its contribution combines with the product of two other couplings, $\lambda_1$ and $\lambda_\kappa$. 
This strong interplay may therefore be viewed as a signature of a nonzero topological nodal-line coupling. Although the coupling $\kappa$ 
alone produces only weak warping of the transverse constant-energy contours in the $(k_x,k_y)$ plane, its interplay with shear strain leads 
to the pronounced variation of the transverse effective masses shown in Fig.~\ref{fig:mlmt}.

The implication of this large deformation potential for $\delta^a_{0.5}$ is particularly striking, especially since the contribution 
from $\delta^a_{1.5}$ was found to be negligible. A shear strain of $1\%$ can induce a change of approximately $620$ meV in the asymmetric-channel 
hopping amplitude $t_{0.5}$.

\section{Summary and Outlook}
In this work, we have constructed a minimal real-space two-band model in terms of two effective orbitals, $\ket{a}$ and $\ket{c}$, residing on the 
anion and cation FCC sublattices of an effective Si lattice. To faithfully reproduce the conduction bands associated with the silicon valleys, these 
orbitals must contain contributions from both the $\Delta_{1}$ and $\Delta_{2'}$ orbital components. The model is described by four hopping parameters: 
one inter-sublattice hopping, $t_d$, and three intra-sublattice hoppings, $t_{\lambda}$, with $\lambda=\mathbf{R}^2/a^2=0.5,1.0,1.5$. The half-integer 
values $\lambda=0.5$ and $1.5$ correspond to hopping between nearest and next-nearest face-centered neighbors, respectively.
 The nearest face centered neighbors are in $x=0$, $y=0$, $z=0$ planes, whereas the next nearest face centered neighbors are at 
$z=\pm a$, $x=\pm a$, and $y=\pm a$ planes. The $\lambda=1$ hopping connects sites along the edges of the conventional unit cell.

We have shown that the $t_{1.5}$ hopping is essential for removing an unphysical conduction-band minimum at the $\Gamma$ point. With this hopping 
included, the resulting four-parameter two-band model provides an accurate description of the band dispersion along the $z$ axis, which is particularly 
relevant to valley-splitting physics.
\begin{table}[tb]
    \centering
    \begin{tabular}{|l|l|l|}
    \hline 
     Hopping (real space)   & $k\cdot p$ Deformation, Eq. (\#) & Effect \\ \hline 
     $\delta^a_d=4.22\varepsilon_{xy}$ eV    & $C_1=16.9$ eV, \eqref{eq:correspondence1} & $X$ gap, $k_1$\\ \hline 
     $\delta^a_{1.5}=-0.287\varepsilon_{xy}$ meV &  $C_l=0.287$ meV, \eqref{eq:mlexy} &  $m_l$\\ \hline
     $\delta^a_{0.5}=61.445\varepsilon_{xy}$ eV & $C_t=62.019$ eV, \eqref{eq:mtexy} & $m_t$\\  \hline 
     $\bar\delta^a_{1.5}=i451.8\varepsilon_{xy}$ meV & $C_u=2.98\cdot 10^6$m/s, \eqref{eq:Cu} &  $k_1$  \\ \hline 
    \end{tabular}
    \caption{Variations of the hopping parameters $\delta^a_\lambda$ for $\lambda=d,0.5,1.5$. The purely imaginary parameter 
    $\bar\delta^a_{1.5}$ appears for the hopping distance $\mathbf{R}^2=1.5a^2$, reflecting the odd $\Delta_{2'}$ content of the effective orbitals
    that breaks $C_{2x}$ mapping between $\ket{a}$ and $\ket{c}$
    and allows hopping amplitudes with opposite signs along the $\pm z$ directions. This new strain-induced modification is necessary 
    to treat the $\tau_1$ and $\tau_2$ channels on equal footing in the valleyor basis and gives rise to vector-potential-like effects in our local model.}
    \label{tab:deltaa}
\end{table}

In addition to reducing the computational effort by an order of magnitude in the number of orbitals compared with the $20$-band model, this simple, 
symmetry-consistent model offers predictive power for determining how hopping parameters change in response to external perturbations. 
This capability stems from the symmetry faithfulness of our two-band real-space model: in the $k\cdot p$ limit, a Taylor expansion around the $X$ point 
reproduces all symmetry-allowed perturbations. This correspondence allows us to use more accurate band-structure methods, such as the $20$-band model 
of Niquet and coworkers~\cite{Niquet2009}, to calculate the corresponding deformation parameters in the $k\cdot p$ limit. By comparing these results 
with the two-band real-space model, we can then identify the associated changes in the hopping parameters of our model.
We have demonstrated this approach for shear strain $\varepsilon_{xy}$. The effects of shear strain on selected features of the band structure, 
summarized in Figs.~\ref{fig:DeformPot} and~\ref{fig:mlmt}, allow us to infer the corresponding changes in the parameters of our two-band real-space model. These changes are summarized in Table~\ref{tab:deltaa}.
An interesting feature of our local model is that it can also accommodate imaginary hopping modifications $\bar\delta^a_{1.5}$, characterized by a substantial velocity potential $C_u$ in Table~\ref{tab:deltaa}. The imaginary nature of these modifications indicates that they affect not only the magnitude of the $t_{1.5}$ hopping amplitude but also its phase. They can therefore be interpreted as an effective Peierls phase, or, equivalently, as arising from an effective gauge field.

Our model provides a foundation for investigating spatially nonuniform effects with low computational cost while retaining quantitative reliability. 
For example, it can be used to study generic background field gradients, which are expected on symmetry grounds to produce robust valley 
splitting~\cite{Steinschuld-SOV}. This framework also enables investigations of magnetic-field gradients generated by 
micromagnets~\cite{Kawakami2014,Yoneda2018,Ferdous2018}, as well as wiggle-well potentials~\cite{Losert2023}, particularly the influence of 
their spatial profiles, including asymmetric wiggles~\cite{Gradwohl2025}.
Moreover, given the symmetry faithfulness of our model, its four hopping parameters can be similarly modified to account for the effects of Ge impurities. 
This provides a computationally inexpensive approach to calculating the electronic structure for arbitrary Ge doping profiles, including 
configurations with random Ge distributions~\cite{paquelet_wuetz_atomic_2022}.

From a different perspective, this model provides a framework for investigating the interplay between the topological nodal-line structure along 
the $XW$ lines and spin-qubit properties. In particular, it may enable qubits to probe topological features located far from the Fermi level. 
The associated Berry singularity in low-symmetry quantum dots may generate Berry curvature that could influence the $g$-factors and their valley dependence~\cite{Volmer2026}. 
Furthermore, the Ising-like arrangement of the $\ket{a}$ and $\ket{c}$ states introduces an Ising--fermion coupling~\cite{Berg2016} into silicon-based quantum dots, opening up the possibility of probing certain aspects of this coupling using spin qubits.

\section*{Acknowledgments}
The tight-binding code implementing the parameters reported by Niquet et al.~\cite{Niquet2009} was generated with the assistance of Claude 
AI and subsequently tested by the author against the results reported in that work. ChatGPT was used to assist with rephrasing parts of the 
manuscript to improve clarity and flow. S.A.J. was supported by EIN-Quantum-NRW. 

\appendix
\section{$sp^3d^5s^*$ Expression for $\ket{a}$ and $\ket{c}$ States}
\label{sec:preciseorbitals}
The precise form of $\Delta_1$ and $\Delta_{2'}$ orbitals depends on the approximation used to 
compute them. For the construction of our model, their symmetries is sufficient. 
One can specify them more accurately by using reasonable 20-band tight-binding approximation 
that also provides corrections to their local nature. To proceed, let us start with a 20-band
$sp^3d^5s^*$ tight-binding parametrization~\cite{Jancu1998,Niquet2009}. We use the parameter values
reported in Ref.~\cite{Niquet2009} that is able to reproduce conduction band features. 
The diagonalization of the $20\times 20$ matrix in the space of basis orbitals 
${\cal H}_{\rm atom}=\{{s},{p_x},{p_y},{p_z},{d_{xy}},{d_{yz}},{d_{zx}},{d_{x^2-y^2}},{d_{z^2}},{s^*}\}$
for each of the physical sublattices $1,2$ gives total of $20$ bands, the $10$ low-lying states of 
which are shown in Fig.~\ref{fig:SiBands}. The $\Delta_1$ and $\Delta_{2'}$ bands are shown with 
green and red, respectively. The plots are based on tight-binding parameterization of Niquet \textit{et al.}~\cite{Niquet2009}.
As shown in this references, the GW computation does not change the valley features compared to the tight-binding bands. 
Therefore the bands are reliable. As can be seen in the $XW$ segment, all the bands remain double degenerate. 
This feature derives from symmetry and holds for other parametrizations such as $sp^3s^*$~\cite{Shtyk2020}. 

Exactly at the $X$ point on the $k_z$ axis, states $5,6$ are degenerate. 
Any linear combination of these states will also remain degenerate. 
To construct more accurate even/odd states than those in Eq.~\eqref{eq:ab}, first we note
that the $z\to -z$ is not the symmetry of Si lattice. 
It has to be supplemented by a quarter diagonal translation $T=a(1,1,1)/4$
that defiens a glide operation $g=m_zT$ that maps the $a$ and $c$ sites to each other. 
Effect of this operator on the vector $(x,y,z)$ is
\begin{equation}
    g_v(x,y,z)=(x+a/4,y+a/4,-z+a/4),
\end{equation}
where the subscript $v$ emphasizes that this operation is valid only in the vector representation, and not in the extra representation $X_1$. 
In the vector representation, one can immediately see that
\begin{equation}
    g_v^2(x,y,z)=(x+a/2,y+a/2,z)
\end{equation}
which is a site on the same sublattice connected by the basis vector $(a/2,a/2,0)$ of the FCC lattice. This implies that
$g^2_v=\mathbb{1}$. This implies that the glide operation $g_v$ has eigenvalues $\pm 1$. 
In the subspace spanned by the two eigenstates $\psi_5$ and $\psi_6$ at the $X$ point, the glide operation, represented by either Eq.~\eqref{eq:gab} 
or Eq.~\eqref{eq:Tac}, satisfies $g^2=-\mathbb{1}$ and therefore has eigenvalues $\pm i$. In either representation, one can construct combinations 
of states that are even or odd under the glide operation.

Within the subspace spanned by $\psi_5$ and $\psi_6$, this can be done as follows. 
We first construct a $10\times 10$ diagonal matrix that encodes the signs associated with the above $sp^3d^5s^*$ basis states:
\begin{equation}
    \mathbb{S}={\rm diag}(1,1,1,-1,1,-1,-1,1,1,1)
\end{equation}
Then using the fact that translation from $a$ to $c$ sites is achieved by multiplication by $-i$ as in Eq.~\eqref{eq:Tac},
the glide operator in the the $20$-dimensional space becomes
\begin{equation}
    g\doteq\begin{bmatrix}
        \mathbb{0} & -i\mathbb{S}\\
        i\mathbb{S} & \mathbb{0}
    \end{bmatrix}
\end{equation}
where $\mathbb{0}$ is a $10\times 10$ matrix of zeros. Denoting the $20\times 2$ matrix composed of $\psi_5$ and $\psi_6$ 
by $B$ as relevant band states, diagonalization of the $2\times 2$ matrix $B^\dagger g B$ and multiplying its $2\times 1$ eigenvectors by
$B$ will give two new states that are even/odd with respect to $g$. For the parametrization of Si bands 
in from Niquet and coworkers~\cite{Niquet2009}, we obtain the following form for even and odd states $\ket{a}^{sp^3d^5s^*}$ and 
$\ket{c}^{sp^3d^5s^*}$:
\begin{widetext}
\begin{align}
    \ket{a}^{sp^3d^5s^*}&\doteq 
    \alpha_s\ket{s}_1+\alpha_z\ket{p_z}_1+\alpha_{xy}\ket{d_{xy}}_1+\alpha_{z^2}\ket{d_{z^2}}_1+\alpha_{s^*}\ket{s^*}_1\nonumber\\
    &-i\alpha_s\ket{s}_2+i\alpha_z\ket{p_z}_2-i\alpha_{xy}\ket{d_{xy}}_2-i\alpha_{z^2}\ket{d_{z^2}}_2-i\alpha_{s^*}\ket{s^*}_2
    \label{eq:gsymmetrized1}\\
    \ket{c}^{sp^3d^5s^*}&\doteq
    \beta_s\ket{s}_1+\beta_z\ket{p_z}_1+\beta_{xy}\ket{d_{xy}}_1+\beta_{z^2}\ket{d_{z^2}}_1+\beta_{s^*}\ket{s^*}_1\nonumber\\
    &+i\beta_s\ket{s}_2-i\beta_z\ket{p_z}_2+i\beta_{xy}\ket{d_{xy}}_2+i\beta_{z^2}\ket{d_{z^2}}_2+i\beta_{s^*}\ket{s^*}_2
    \label{eq:gsymmetrized2}
\end{align}
\end{widetext}
where the subscripts $1$ and $2$ label the two sublattices of the physical silicon lattice used in the $20$-band model of Niquet and coworkers, 
and the complex coefficients $\alpha_{\rm orb}$ and $\beta_{\rm orb}$ for the atomic orbitals $\mbox{orb}=s,p_z,d_{xy},d_{z^2},s^*$ are listed in 
Table~\ref{tab:coefficents}. The remaining atomic orbitals do not contribute to the effective orbitals $\ket{a}^{sp^3d^5s^*}$ or $\ket{c}^{sp^3d^5s^*}$.
By construction, these effective orbitals are even or odd under the properly defined glide operation $g$ within the two-dimensional space spanned by the 
valley states $\psi_5$ and $\psi_6$. Furthermore, according to Eq.~\eqref{eq:Tgauged}, these effective degrees of freedom reside on an effective silicon lattice.
It is readily verified that the effective states given in Eqs.~\eqref{eq:gsymmetrized1} and~\eqref{eq:gsymmetrized2} are even and odd, 
respectively, under the glide operation $g=m_zT$: The translation $T$ maps each $\ket{\mbox{orb}}_1$ state onto the corresponding $\ket{\mbox{orb}}_2$ 
state, while $m_z$ changes the sign only of the $p_z$ orbital. 

\begin{table}[t]
    \centering
    \begin{tabular}{|c|c|c|}
         \hline
         atomic orbital & $\alpha_{\rm orb}$ & $\beta_{\rm orb}$\\
         \hline
          $s$       &  $-0.28214$   & $-0.28214$ \\
          $p_z$     &  $+0.40508$   & $-0.40508$ \\
          $d_{xy}$  &  $-0.31554$   & $+0.31554$ \\
          $d_{z^2}$ &  $-0.38198$   & $-0.38198$ \\
          $s^*$     &  $+0.10410$   & $+0.10410$\\
          \hline
    \end{tabular}
    \caption{The coefficients $\alpha_{\rm orb}$ and $\beta_{\rm orb}$ defining the glide-symmetrized states~\eqref{eq:gsymmetrized1} 
    and~\eqref{eq:gsymmetrized2} at the $X$ point. Only the orbitals $\mbox{"orb"}$ listed in the first column of table contribute to these states; the remaining orbitals 
    do not participate in forming the effective $\ket{a}$ (even) and $\ket{c}$ (odd) states at this level of approximation.}
    \label{tab:coefficents}
\end{table}

As shown in Table~\ref{tab:coefficents}, the coefficients have the same absolute magnitudes, suggesting that the effective 
states $\ket{a}^{sp^3d^5s^*}$ and $\ket{c}^{sp^3d^5s^*}$ may be related.
To establish this relation, we note that a $\pi$ rotation about either the $x$ or $y$ axis anticommutes with $g$. Consider, for example, 
the rotation $C_{2x}$. If $\ket{\psi}$ is an eigenstate of $g$ with eigenvalue $\gamma=\pm 1$, then
\begin{equation}
   g\left(C_{2x}\ket{\psi}\right) = -C_{2x}g\ket{\psi}=-C_{2x}\gamma\ket{\psi}=(-\gamma)\left(C_{2x}\ket{\psi}\right).
\end{equation}
Thus, if $\ket{\psi}$ is an eigenstate of $g$ with eigenvalue $\gamma$, the rotated state $C_[2x]\ket{\psi}$ is an eigenstate with 
eigenvalue $-\gamma$. It follows that the two states in Eqs.~\eqref{eq:gsymmetrized1} and~\eqref{eq:gsymmetrized2} are mapped onto each other 
by a $\pi$ rotation about the transverse $x$ axis.
This can be direclty verified in the table of coefficients~\ref{tab:coefficents}. 

Using Eq.~\eqref{eq:ab} to compute valleyor states $\ket{X_1^\pm}$ from Eqs.~\eqref{eq:gsymmetrized1} and~\eqref{eq:gsymmetrized2} we obtain
\begin{widetext}
\begin{eqnarray}
   \ket{X_1^+}^{sp^3d^5s^*}&=&\sqrt 2\left(\alpha_s\ket{s}_1+ \alpha_{z^2}\ket{d_{z^2}}_1+\alpha_{s^*}\ket{s^*}_1+i\alpha_{z}\ket{p_z}_2-i\alpha_{xy}\ket{d_{xy}}_2\right)\nonumber\\
   \ket{X_1^-}^{sp^3d^5s^*}&=&-i\sqrt 2\left(\alpha_s\ket{s}_2+ \alpha_{z^2}\ket{d_{z^2}}_2+\alpha_{s^*}\ket{s^*}_2+i\alpha_{z}\ket{p_z}_1+i\alpha_{xy}\ket{d_{xy}}_1\right)
\end{eqnarray}
\end{widetext}
The above equation also has even ($s,d_{z^2},s^*$) and odd ($p_z,d_{xy}$) atomic orbital parts similar to 
Eqs.~\eqref{eq:gsymmetrized1} and~\eqref{eq:gsymmetrized2}. 
In the valleyor basis, even and odd parts are have also a phase difference $i$. 
This relative phase of $i$ is essential for obtaining the correct signs in 
Eq.~\eqref{eq:formp}, which gives rise to a shear-strain contribution in the $\tau_1$ channel, as described by Eq.~\eqref{eq:Cu}.
One can consider the atomic orbitals depicted in Fig.~\ref{fig:DeltaOrbitals} as
schematic representation of the even and odd parts of the above orbitals.

\newpage
\bibliography{references}

\begin{thebibliography}{31}%
\makeatletter
\providecommand \@ifxundefined [1]{%
 \@ifx{#1\undefined}
}%
\providecommand \@ifnum [1]{%
 \ifnum #1\expandafter \@firstoftwo
 \else \expandafter \@secondoftwo
 \fi
}%
\providecommand \@ifx [1]{%
 \ifx #1\expandafter \@firstoftwo
 \else \expandafter \@secondoftwo
 \fi
}%
\providecommand \natexlab [1]{#1}%
\providecommand \enquote  [1]{``#1''}%
\providecommand \bibnamefont  [1]{#1}%
\providecommand \bibfnamefont [1]{#1}%
\providecommand \citenamefont [1]{#1}%
\providecommand \href@noop [0]{\@secondoftwo}%
\providecommand \href [0]{\begingroup \@sanitize@url \@href}%
\providecommand \@href[1]{\@@startlink{#1}\@@href}%
\providecommand \@@href[1]{\endgroup#1\@@endlink}%
\providecommand \@sanitize@url [0]{\catcode `\\12\catcode `\$12\catcode
  `\&12\catcode `\#12\catcode `\^12\catcode `\_12\catcode `\%12\relax}%
\providecommand \@@startlink[1]{}%
\providecommand \@@endlink[0]{}%
\providecommand \url  [0]{\begingroup\@sanitize@url \@url }%
\providecommand \@url [1]{\endgroup\@href {#1}{\urlprefix }}%
\providecommand \urlprefix  [0]{URL }%
\providecommand \Eprint [0]{\href }%
\providecommand \doibase [0]{http://dx.doi.org/}%
\providecommand \selectlanguage [0]{\@gobble}%
\providecommand \bibinfo  [0]{\@secondoftwo}%
\providecommand \bibfield  [0]{\@secondoftwo}%
\providecommand \translation [1]{[#1]}%
\providecommand \BibitemOpen [0]{}%
\providecommand \bibitemStop [0]{}%
\providecommand \bibitemNoStop [0]{.\EOS\space}%
\providecommand \EOS [0]{\spacefactor3000\relax}%
\providecommand \BibitemShut  [1]{\csname bibitem#1\endcsname}%
\let\auto@bib@innerbib\@empty
\bibitem [{\citenamefont {Yu}\ and\ \citenamefont
  {Cardona}(2010)}]{YuCardona2010}%
  \BibitemOpen
  \bibfield  {author} {\bibinfo {author} {\bibfnamefont {Peter~Y.}\
  \bibnamefont {Yu}}\ and\ \bibinfo {author} {\bibfnamefont {Manuel}\
  \bibnamefont {Cardona}},\ }\href {\doibase 10.1007/978-3-642-00710-1} {\emph
  {\bibinfo {title} {Fundamentals of Semiconductors: Physics and Materials
  Properties}}},\ \bibinfo {edition} {4th}\ ed.,\ Graduate Texts in Physics\
  (\bibinfo  {publisher} {Springer},\ \bibinfo {address} {Berlin, Heidelberg},\
  \bibinfo {year} {2010})\BibitemShut {NoStop}%
\bibitem [{\citenamefont {Jones}(1960)}]{Jones1960BZ}%
  \BibitemOpen
  \bibfield  {author} {\bibinfo {author} {\bibfnamefont {Harry}\ \bibnamefont
  {Jones}},\ }\href@noop {} {\emph {\bibinfo {title} {The Theory of Brillouin
  Zones and Electronic States in Crystals}}}\ (\bibinfo  {publisher}
  {North-Holland Publishing Company},\ \bibinfo {address} {Amsterdam},\
  \bibinfo {year} {1960})\BibitemShut {NoStop}%
\bibitem [{\citenamefont {Jafari}\ \emph {et~al.}(2026)\citenamefont {Jafari},
  \citenamefont {Bluhm},\ and\ \citenamefont {DiVincenzo}}]{Jafari2026}%
  \BibitemOpen
  \bibfield  {author} {\bibinfo {author} {\bibfnamefont {S.~A.}\ \bibnamefont
  {Jafari}}, \bibinfo {author} {\bibfnamefont {Hendrik}\ \bibnamefont {Bluhm}},
  \ and\ \bibinfo {author} {\bibfnamefont {David~P.}\ \bibnamefont
  {DiVincenzo}},\ }\bibfield  {title} {\enquote {\bibinfo {title} {Zeeman-like
  coupling to valley degree of freedom in si-based spin qubits},}\ }\href
  {\doibase 10.1103/64lc-9d5w} {\bibfield  {journal} {\bibinfo  {journal}
  {Physical Review B}\ }\textbf {\bibinfo {volume} {113}} (\bibinfo {year}
  {2026}),\ 10.1103/64lc-9d5w}\BibitemShut {NoStop}%
\bibitem [{\citenamefont {Cvitkovich}\ \emph {et~al.}(2026)\citenamefont
  {Cvitkovich}, \citenamefont {Salamone}, \citenamefont {Wilhelmer},
  \citenamefont {Martinez}, \citenamefont {Grasser},\ and\ \citenamefont
  {Niquet}}]{Cvitkovich2026}%
  \BibitemOpen
  \bibfield  {author} {\bibinfo {author} {\bibfnamefont {Lukas}\ \bibnamefont
  {Cvitkovich}}, \bibinfo {author} {\bibfnamefont {Tancredi}\ \bibnamefont
  {Salamone}}, \bibinfo {author} {\bibfnamefont {Christoph}\ \bibnamefont
  {Wilhelmer}}, \bibinfo {author} {\bibfnamefont {Biel}\ \bibnamefont
  {Martinez}}, \bibinfo {author} {\bibfnamefont {Tibor}\ \bibnamefont
  {Grasser}}, \ and\ \bibinfo {author} {\bibfnamefont {Yann-Michel}\
  \bibnamefont {Niquet}},\ }\bibfield  {title} {\enquote {\bibinfo {title}
  {Valley splitting in si/sige heterostructures from first principles},}\
  }\href {\doibase 10.1103/frx3-41bz} {\bibfield  {journal} {\bibinfo
  {journal} {Physical Review B}\ }\textbf {\bibinfo {volume} {113}} (\bibinfo
  {year} {2026}),\ 10.1103/frx3-41bz}\BibitemShut {NoStop}%
\bibitem [{\citenamefont {Steinschuld}\ \emph
  {et~al.}(2026{\natexlab{a}})\citenamefont {Steinschuld}, \citenamefont
  {Bluhm}, \citenamefont {Schreiber},\ and\ \citenamefont
  {Jafari}}]{Steinschuld-SOV}%
  \BibitemOpen
  \bibfield  {author} {\bibinfo {author} {\bibfnamefont {Johannes L.~P.}\
  \bibnamefont {Steinschuld}}, \bibinfo {author} {\bibfnamefont {Hendrik~J.}\
  \bibnamefont {Bluhm}}, \bibinfo {author} {\bibfnamefont {Lars~R.}\
  \bibnamefont {Schreiber}}, \ and\ \bibinfo {author} {\bibfnamefont
  {Seyed~Akbar}\ \bibnamefont {Jafari}},\ }\href@noop {} {\enquote {\bibinfo
  {title} {Valley-enabled intrinsic {Dresselhaus} spin-orbit coupling in
  silicon},}\ } (\bibinfo {year} {2026}{\natexlab{a}}),\ \Eprint
  {http://arxiv.org/abs/arXiv:2608.29785} {arXiv:2608.29785} \BibitemShut
  {NoStop}%
\bibitem [{\citenamefont {Burkard}\ \emph {et~al.}(2023)\citenamefont
  {Burkard}, \citenamefont {Ladd}, \citenamefont {Pan}, \citenamefont
  {Nichol},\ and\ \citenamefont {Petta}}]{Burkard2023}%
  \BibitemOpen
  \bibfield  {author} {\bibinfo {author} {\bibfnamefont {Guido}\ \bibnamefont
  {Burkard}}, \bibinfo {author} {\bibfnamefont {Thaddeus~D.}\ \bibnamefont
  {Ladd}}, \bibinfo {author} {\bibfnamefont {Andrew}\ \bibnamefont {Pan}},
  \bibinfo {author} {\bibfnamefont {John~M.}\ \bibnamefont {Nichol}}, \ and\
  \bibinfo {author} {\bibfnamefont {Jason~R.}\ \bibnamefont {Petta}},\
  }\bibfield  {title} {\enquote {\bibinfo {title} {Semiconductor spin
  qubits},}\ }\href {\doibase 10.1103/revmodphys.95.025003} {\bibfield
  {journal} {\bibinfo  {journal} {Reviews of Modern Physics}\ }\textbf
  {\bibinfo {volume} {95}} (\bibinfo {year} {2023}),\
  10.1103/revmodphys.95.025003}\BibitemShut {NoStop}%
\bibitem [{\citenamefont {Thayil}\ \emph {et~al.}(2025)\citenamefont {Thayil},
  \citenamefont {Ermoneit},\ and\ \citenamefont {Kantner}}]{Thayil2025}%
  \BibitemOpen
  \bibfield  {author} {\bibinfo {author} {\bibfnamefont {Abel}\ \bibnamefont
  {Thayil}}, \bibinfo {author} {\bibfnamefont {Lasse}\ \bibnamefont
  {Ermoneit}}, \ and\ \bibinfo {author} {\bibfnamefont {Markus}\ \bibnamefont
  {Kantner}},\ }\bibfield  {title} {\enquote {\bibinfo {title} {Theory of
  valley splitting in si/sige spin qubits: Interplay of strain, resonances, and
  random alloy disorder},}\ }\href {\doibase 10.1103/4sdz-f9cr} {\bibfield
  {journal} {\bibinfo  {journal} {Physical Review B}\ }\textbf {\bibinfo
  {volume} {112}} (\bibinfo {year} {2025}),\ 10.1103/4sdz-f9cr}\BibitemShut
  {NoStop}%
\bibitem [{\citenamefont {Friesen}\ \emph {et~al.}(2006)\citenamefont
  {Friesen}, \citenamefont {Eriksson},\ and\ \citenamefont
  {Coppersmith}}]{Friesen2006}%
  \BibitemOpen
  \bibfield  {author} {\bibinfo {author} {\bibfnamefont {Mark}\ \bibnamefont
  {Friesen}}, \bibinfo {author} {\bibfnamefont {M.~A.}\ \bibnamefont
  {Eriksson}}, \ and\ \bibinfo {author} {\bibfnamefont {S.~N.}\ \bibnamefont
  {Coppersmith}},\ }\bibfield  {title} {\enquote {\bibinfo {title} {Magnetic
  field dependence of valley splitting in realistic si/sige quantum wells},}\
  }\href {\doibase 10.1063/1.2387975} {\bibfield  {journal} {\bibinfo
  {journal} {Applied Physics Letters}\ }\textbf {\bibinfo {volume} {89}}
  (\bibinfo {year} {2006}),\ 10.1063/1.2387975}\BibitemShut {NoStop}%
\bibitem [{\citenamefont {Losert}\ \emph {et~al.}(2023)\citenamefont {Losert},
  \citenamefont {Eriksson}, \citenamefont {Joynt}, \citenamefont {Rahman},
  \citenamefont {Scappucci}, \citenamefont {Coppersmith},\ and\ \citenamefont
  {Friesen}}]{Losert2023}%
  \BibitemOpen
  \bibfield  {author} {\bibinfo {author} {\bibfnamefont {Merritt~P.}\
  \bibnamefont {Losert}}, \bibinfo {author} {\bibfnamefont {M.~A.}\
  \bibnamefont {Eriksson}}, \bibinfo {author} {\bibfnamefont {Robert}\
  \bibnamefont {Joynt}}, \bibinfo {author} {\bibfnamefont {Rajib}\ \bibnamefont
  {Rahman}}, \bibinfo {author} {\bibfnamefont {Giordano}\ \bibnamefont
  {Scappucci}}, \bibinfo {author} {\bibfnamefont {Susan~N.}\ \bibnamefont
  {Coppersmith}}, \ and\ \bibinfo {author} {\bibfnamefont {Mark}\ \bibnamefont
  {Friesen}},\ }\bibfield  {title} {\enquote {\bibinfo {title} {Practical
  strategies for enhancing the valley splitting in si/sige quantum wells},}\
  }\href {\doibase 10.1103/physrevb.108.125405} {\bibfield  {journal} {\bibinfo
   {journal} {Physical Review B}\ }\textbf {\bibinfo {volume} {108}} (\bibinfo
  {year} {2023}),\ 10.1103/physrevb.108.125405}\BibitemShut {NoStop}%
\bibitem [{\citenamefont {Woods}\ \emph {et~al.}(2024)\citenamefont {Woods},
  \citenamefont {Soomro}, \citenamefont {Joseph}, \citenamefont {Frink},
  \citenamefont {Joynt}, \citenamefont {Eriksson},\ and\ \citenamefont
  {Friesen}}]{Woods2024}%
  \BibitemOpen
  \bibfield  {author} {\bibinfo {author} {\bibfnamefont {Benjamin~D.}\
  \bibnamefont {Woods}}, \bibinfo {author} {\bibfnamefont {Hudaiba}\
  \bibnamefont {Soomro}}, \bibinfo {author} {\bibfnamefont {E.~S.}\
  \bibnamefont {Joseph}}, \bibinfo {author} {\bibfnamefont {Collin C.~D.}\
  \bibnamefont {Frink}}, \bibinfo {author} {\bibfnamefont {Robert}\
  \bibnamefont {Joynt}}, \bibinfo {author} {\bibfnamefont {M.~A.}\ \bibnamefont
  {Eriksson}}, \ and\ \bibinfo {author} {\bibfnamefont {Mark}\ \bibnamefont
  {Friesen}},\ }\bibfield  {title} {\enquote {\bibinfo {title} {Coupling
  conduction-band valleys in sige heterostructures via shear strain and ge
  concentration oscillations},}\ }\href {\doibase 10.1038/s41534-024-00853-6}
  {\bibfield  {journal} {\bibinfo  {journal} {npj Quantum Information}\
  }\textbf {\bibinfo {volume} {10}} (\bibinfo {year} {2024}),\
  10.1038/s41534-024-00853-6}\BibitemShut {NoStop}%
\bibitem [{\citenamefont {Volmer}\ \emph {et~al.}(2024)\citenamefont {Volmer},
  \citenamefont {Struck}, \citenamefont {Sala}, \citenamefont {Chen},
  \citenamefont {Oberl\"{a}nder}, \citenamefont {Offermann}, \citenamefont
  {Xue}, \citenamefont {Visser}, \citenamefont {Tu}, \citenamefont
  {Trellenkamp}, \citenamefont {Cywiński}, \citenamefont {Bluhm},\ and\
  \citenamefont {Schreiber}}]{Volmer2024}%
  \BibitemOpen
  \bibfield  {author} {\bibinfo {author} {\bibfnamefont {Mats}\ \bibnamefont
  {Volmer}}, \bibinfo {author} {\bibfnamefont {Tom}\ \bibnamefont {Struck}},
  \bibinfo {author} {\bibfnamefont {Arnau}\ \bibnamefont {Sala}}, \bibinfo
  {author} {\bibfnamefont {Bingjie}\ \bibnamefont {Chen}}, \bibinfo {author}
  {\bibfnamefont {Max}\ \bibnamefont {Oberl\"{a}nder}}, \bibinfo {author}
  {\bibfnamefont {Tobias}\ \bibnamefont {Offermann}}, \bibinfo {author}
  {\bibfnamefont {Ran}\ \bibnamefont {Xue}}, \bibinfo {author} {\bibfnamefont
  {Lino}\ \bibnamefont {Visser}}, \bibinfo {author} {\bibfnamefont {Jhih-Sian}\
  \bibnamefont {Tu}}, \bibinfo {author} {\bibfnamefont {Stefan}\ \bibnamefont
  {Trellenkamp}}, \bibinfo {author} {\bibfnamefont {Łukasz}\ \bibnamefont
  {Cywiński}}, \bibinfo {author} {\bibfnamefont {Hendrik}\ \bibnamefont
  {Bluhm}}, \ and\ \bibinfo {author} {\bibfnamefont {Lars~R.}\ \bibnamefont
  {Schreiber}},\ }\bibfield  {title} {\enquote {\bibinfo {title} {Mapping of
  valley splitting by conveyor-mode spin-coherent electron shuttling},}\ }\href
  {\doibase 10.1038/s41534-024-00852-7} {\bibfield  {journal} {\bibinfo
  {journal} {npj Quantum Information}\ }\textbf {\bibinfo {volume} {10}}
  (\bibinfo {year} {2024}),\ 10.1038/s41534-024-00852-7}\BibitemShut {NoStop}%
\bibitem [{\citenamefont {Volmer}\ \emph {et~al.}(2026)\citenamefont {Volmer},
  \citenamefont {Struck}, \citenamefont {Sala}, \citenamefont {Tu},
  \citenamefont {Trellenkamp}, \citenamefont {Esposti}, \citenamefont
  {Scappucci}, \citenamefont {Bluhm}, \citenamefont {Cywiński},\ and\
  \citenamefont {Schreiber}}]{Volmer2026}%
  \BibitemOpen
  \bibfield  {author} {\bibinfo {author} {\bibfnamefont {Mats}\ \bibnamefont
  {Volmer}}, \bibinfo {author} {\bibfnamefont {Tom}\ \bibnamefont {Struck}},
  \bibinfo {author} {\bibfnamefont {Arnau}\ \bibnamefont {Sala}}, \bibinfo
  {author} {\bibfnamefont {Jhih-Sian}\ \bibnamefont {Tu}}, \bibinfo {author}
  {\bibfnamefont {Stefan}\ \bibnamefont {Trellenkamp}}, \bibinfo {author}
  {\bibfnamefont {Davide~Degli}\ \bibnamefont {Esposti}}, \bibinfo {author}
  {\bibfnamefont {Giordano}\ \bibnamefont {Scappucci}}, \bibinfo {author}
  {\bibfnamefont {Hendrik}\ \bibnamefont {Bluhm}}, \bibinfo {author}
  {\bibfnamefont {Łukasz}\ \bibnamefont {Cywiński}}, \ and\ \bibinfo {author}
  {\bibfnamefont {Lars~R.}\ \bibnamefont {Schreiber}},\ }\href {\doibase
  10.48550/ARXIV.2603.01844} {\enquote {\bibinfo {title} {Mapping g-factors and
  complex intervalley coupling in si/sige by conveyor-mode shuttling},}\ }
  (\bibinfo {year} {2026})\BibitemShut {NoStop}%
\bibitem [{\citenamefont {Niquet}\ \emph {et~al.}(2009)\citenamefont {Niquet},
  \citenamefont {Rideau}, \citenamefont {Tavernier}, \citenamefont {Jaouen},\
  and\ \citenamefont {Blase}}]{Niquet2009}%
  \BibitemOpen
  \bibfield  {author} {\bibinfo {author} {\bibfnamefont {Y.~M.}\ \bibnamefont
  {Niquet}}, \bibinfo {author} {\bibfnamefont {D.}~\bibnamefont {Rideau}},
  \bibinfo {author} {\bibfnamefont {C.}~\bibnamefont {Tavernier}}, \bibinfo
  {author} {\bibfnamefont {H.}~\bibnamefont {Jaouen}}, \ and\ \bibinfo {author}
  {\bibfnamefont {X.}~\bibnamefont {Blase}},\ }\bibfield  {title} {\enquote
  {\bibinfo {title} {Onsite matrix elements of the tight-binding {H}amiltonian
  of a strained crystal: Application to silicon, germanium, and their
  alloys},}\ }\href {\doibase 10.1103/PhysRevB.79.245201} {\bibfield  {journal}
  {\bibinfo  {journal} {Phys. Rev. B}\ }\textbf {\bibinfo {volume} {79}},\
  \bibinfo {pages} {245201} (\bibinfo {year} {2009})}\BibitemShut {NoStop}%
\bibitem [{\citenamefont {Shtyk}\ and\ \citenamefont
  {Chamon}(2020)}]{Shtyk2020}%
  \BibitemOpen
  \bibfield  {author} {\bibinfo {author} {\bibfnamefont {A.}~\bibnamefont
  {Shtyk}}\ and\ \bibinfo {author} {\bibfnamefont {C.}~\bibnamefont {Chamon}},\
  }\bibfield  {title} {\enquote {\bibinfo {title} {Topological electronic
  properties of silicon},}\ }\href {\doibase 10.1103/physrevb.102.195125}
  {\bibfield  {journal} {\bibinfo  {journal} {Physical Review B}\ }\textbf
  {\bibinfo {volume} {102}} (\bibinfo {year} {2020}),\
  10.1103/physrevb.102.195125}\BibitemShut {NoStop}%
\bibitem [{\citenamefont {Hensel}\ \emph {et~al.}(1965)\citenamefont {Hensel},
  \citenamefont {Hasegawa},\ and\ \citenamefont {Nakayama}}]{Hensel1965}%
  \BibitemOpen
  \bibfield  {author} {\bibinfo {author} {\bibfnamefont {J.~C.}\ \bibnamefont
  {Hensel}}, \bibinfo {author} {\bibfnamefont {H.}~\bibnamefont {Hasegawa}}, \
  and\ \bibinfo {author} {\bibfnamefont {M.}~\bibnamefont {Nakayama}},\
  }\bibfield  {title} {\enquote {\bibinfo {title} {Cyclotron resonance in
  uniaxially stressed silicon. ii. nature of the covalent bond},}\ }\href
  {\doibase 10.1103/physrev.138.a225} {\bibfield  {journal} {\bibinfo
  {journal} {Physical Review}\ }\textbf {\bibinfo {volume} {138}},\ \bibinfo
  {pages} {A225–A238} (\bibinfo {year} {1965})}\BibitemShut {NoStop}%
\bibitem [{\citenamefont {Dresselhaus}\ \emph {et~al.}(2008)\citenamefont
  {Dresselhaus}, \citenamefont {Dresselhaus},\ and\ \citenamefont
  {Jorio}}]{Dresselhaus2008}%
  \BibitemOpen
  \bibfield  {author} {\bibinfo {author} {\bibfnamefont {M.~S.}\ \bibnamefont
  {Dresselhaus}}, \bibinfo {author} {\bibfnamefont {G.}~\bibnamefont
  {Dresselhaus}}, \ and\ \bibinfo {author} {\bibfnamefont {A.}~\bibnamefont
  {Jorio}},\ }\href {\doibase 10.1007/978-3-540-32899-5} {\emph {\bibinfo
  {title} {Group Theory: Application to the Physics of Condensed Matter}}}\
  (\bibinfo  {publisher} {Springer Berlin Heidelberg},\ \bibinfo {year}
  {2008})\BibitemShut {NoStop}%
\bibitem [{\citenamefont {Jancu}\ \emph {et~al.}(1998)\citenamefont {Jancu},
  \citenamefont {Scholz}, \citenamefont {Beltram},\ and\ \citenamefont
  {Bassani}}]{Jancu1998}%
  \BibitemOpen
  \bibfield  {author} {\bibinfo {author} {\bibfnamefont {Jean-Marc}\
  \bibnamefont {Jancu}}, \bibinfo {author} {\bibfnamefont {Reinhard}\
  \bibnamefont {Scholz}}, \bibinfo {author} {\bibfnamefont {Fabio}\
  \bibnamefont {Beltram}}, \ and\ \bibinfo {author} {\bibfnamefont {Franco}\
  \bibnamefont {Bassani}},\ }\bibfield  {title} {\enquote {\bibinfo {title}
  {Empirical spds$^*$ tight-binding calculation for cubic semiconductors:
  General method and material parameters},}\ }\href {\doibase
  10.1103/physrevb.57.6493} {\bibfield  {journal} {\bibinfo  {journal}
  {Physical Review B}\ }\textbf {\bibinfo {volume} {57}},\ \bibinfo {pages}
  {6493–6507} (\bibinfo {year} {1998})}\BibitemShut {NoStop}%
\bibitem [{\citenamefont {Sakurai}\ and\ \citenamefont
  {Napolitano}(2020)}]{Sakurai2020}%
  \BibitemOpen
  \bibfield  {author} {\bibinfo {author} {\bibfnamefont {J.~J.}\ \bibnamefont
  {Sakurai}}\ and\ \bibinfo {author} {\bibfnamefont {Jim}\ \bibnamefont
  {Napolitano}},\ }\href {\doibase 10.1017/9781108587280} {\emph {\bibinfo
  {title} {Modern Quantum Mechanics}}}\ (\bibinfo  {publisher} {Cambridge
  University Press},\ \bibinfo {year} {2020})\BibitemShut {NoStop}%
\bibitem [{\citenamefont {Schattner}\ \emph {et~al.}(2016)\citenamefont
  {Schattner}, \citenamefont {Lederer}, \citenamefont {Kivelson},\ and\
  \citenamefont {Berg}}]{Berg2016}%
  \BibitemOpen
  \bibfield  {author} {\bibinfo {author} {\bibfnamefont {Yoni}\ \bibnamefont
  {Schattner}}, \bibinfo {author} {\bibfnamefont {Samuel}\ \bibnamefont
  {Lederer}}, \bibinfo {author} {\bibfnamefont {Steven~A.}\ \bibnamefont
  {Kivelson}}, \ and\ \bibinfo {author} {\bibfnamefont {Erez}\ \bibnamefont
  {Berg}},\ }\bibfield  {title} {\enquote {\bibinfo {title} {Ising nematic
  quantum critical point in a metal: A monte carlo study},}\ }\href {\doibase
  10.1103/physrevx.6.031028} {\bibfield  {journal} {\bibinfo  {journal}
  {Physical Review X}\ }\textbf {\bibinfo {volume} {6}} (\bibinfo {year}
  {2016}),\ 10.1103/physrevx.6.031028}\BibitemShut {NoStop}%
\bibitem [{\citenamefont {Steinschuld}\ \emph
  {et~al.}(2026{\natexlab{b}})\citenamefont {Steinschuld}, \citenamefont
  {Bluhm},\ and\ \citenamefont {Jafari}}]{Steinschuld-Nonperturbative}%
  \BibitemOpen
  \bibfield  {author} {\bibinfo {author} {\bibfnamefont {Johannes L.~P.}\
  \bibnamefont {Steinschuld}}, \bibinfo {author} {\bibfnamefont {Hendrik~J.}\
  \bibnamefont {Bluhm}}, \ and\ \bibinfo {author} {\bibfnamefont {Seyed~Akbar}\
  \bibnamefont {Jafari}},\ }\href@noop {} {\enquote {\bibinfo {title}
  {Non-perturbative theory of valley splitting in {Si} qubits from variational
  wave function: periodic effects of shear strain and asymptotic freedom in the
  wiggle-well potential},}\ } (\bibinfo {year} {2026}{\natexlab{b}}),\ \Eprint
  {http://arxiv.org/abs/arXiv:2609.08839} {arXiv:2609.08839} \BibitemShut
  {NoStop}%
\bibitem [{\citenamefont {Windbacher}\ \emph {et~al.}(2010)\citenamefont
  {Windbacher}, \citenamefont {Sverdlov}, \citenamefont {Baumgartner},\ and\
  \citenamefont {Selberherr}}]{Windbacher2010}%
  \BibitemOpen
  \bibfield  {author} {\bibinfo {author} {\bibfnamefont {Thomas}\ \bibnamefont
  {Windbacher}}, \bibinfo {author} {\bibfnamefont {Viktor}\ \bibnamefont
  {Sverdlov}}, \bibinfo {author} {\bibfnamefont {Oskar}\ \bibnamefont
  {Baumgartner}}, \ and\ \bibinfo {author} {\bibfnamefont {Siegfried}\
  \bibnamefont {Selberherr}},\ }\bibfield  {title} {\enquote {\bibinfo {title}
  {Electron subband structure in strained silicon utb films from the
  hensel–hasegawa–nakayama model – part 1 analytical consideration and
  strain-induced valley splitting},}\ }\href {\doibase
  10.1016/j.sse.2009.12.008} {\bibfield  {journal} {\bibinfo  {journal}
  {Solid-State Electronics}\ }\textbf {\bibinfo {volume} {54}},\ \bibinfo
  {pages} {137–142} (\bibinfo {year} {2010})}\BibitemShut {NoStop}%
\bibitem [{\citenamefont {Ginsparg}\ and\ \citenamefont
  {Wilson}(1982)}]{Ginsparg1982}%
  \BibitemOpen
  \bibfield  {author} {\bibinfo {author} {\bibfnamefont {Paul~H.}\ \bibnamefont
  {Ginsparg}}\ and\ \bibinfo {author} {\bibfnamefont {Kenneth~G.}\ \bibnamefont
  {Wilson}},\ }\bibfield  {title} {\enquote {\bibinfo {title} {A remnant of
  chiral symmetry on the lattice},}\ }\href {\doibase 10.1103/physrevd.25.2649}
  {\bibfield  {journal} {\bibinfo  {journal} {Physical Review D}\ }\textbf
  {\bibinfo {volume} {25}},\ \bibinfo {pages} {2649–2657} (\bibinfo {year}
  {1982})}\BibitemShut {NoStop}%
\bibitem [{\citenamefont {Bernevig}\ \emph {et~al.}(2006)\citenamefont
  {Bernevig}, \citenamefont {Hughes},\ and\ \citenamefont
  {Zhang}}]{Bernevig2006}%
  \BibitemOpen
  \bibfield  {author} {\bibinfo {author} {\bibfnamefont {B.~Andrei}\
  \bibnamefont {Bernevig}}, \bibinfo {author} {\bibfnamefont {Taylor~L.}\
  \bibnamefont {Hughes}}, \ and\ \bibinfo {author} {\bibfnamefont {Shou-Cheng}\
  \bibnamefont {Zhang}},\ }\bibfield  {title} {\enquote {\bibinfo {title}
  {Quantum spin hall effect and topological phase transition in hgte quantum
  wells},}\ }\href {\doibase 10.1126/science.1133734} {\bibfield  {journal}
  {\bibinfo  {journal} {Science}\ }\textbf {\bibinfo {volume} {314}},\ \bibinfo
  {pages} {1757–1761} (\bibinfo {year} {2006})}\BibitemShut {NoStop}%
\bibitem [{\citenamefont {Qi}\ \emph {et~al.}(2006)\citenamefont {Qi},
  \citenamefont {Wu},\ and\ \citenamefont {Zhang}}]{Qi2006}%
  \BibitemOpen
  \bibfield  {author} {\bibinfo {author} {\bibfnamefont {Xiao-Liang}\
  \bibnamefont {Qi}}, \bibinfo {author} {\bibfnamefont {Yong-Shi}\ \bibnamefont
  {Wu}}, \ and\ \bibinfo {author} {\bibfnamefont {Shou-Cheng}\ \bibnamefont
  {Zhang}},\ }\bibfield  {title} {\enquote {\bibinfo {title} {Topological
  quantization of the spin hall effect in two-dimensional paramagnetic
  semiconductors},}\ }\href {\doibase 10.1103/physrevb.74.085308} {\bibfield
  {journal} {\bibinfo  {journal} {Physical Review B}\ }\textbf {\bibinfo
  {volume} {74}} (\bibinfo {year} {2006}),\
  10.1103/physrevb.74.085308}\BibitemShut {NoStop}%
\bibitem [{\citenamefont {Sverdlov}\ and\ \citenamefont
  {Selberherr}(2008)}]{Sverdlov2008}%
  \BibitemOpen
  \bibfield  {author} {\bibinfo {author} {\bibfnamefont {Viktor}\ \bibnamefont
  {Sverdlov}}\ and\ \bibinfo {author} {\bibfnamefont {Siegfried}\ \bibnamefont
  {Selberherr}},\ }\bibfield  {title} {\enquote {\bibinfo {title} {Electron
  subband structure and controlled valley splitting in silicon thin-body soi
  fets: Two-band k·p theory and beyond},}\ }\href {\doibase
  10.1016/j.sse.2008.06.054} {\bibfield  {journal} {\bibinfo  {journal}
  {Solid-State Electronics}\ }\textbf {\bibinfo {volume} {52}},\ \bibinfo
  {pages} {1861–1866} (\bibinfo {year} {2008})}\BibitemShut {NoStop}%
\bibitem [{\citenamefont {Laude}\ \emph {et~al.}(1971)\citenamefont {Laude},
  \citenamefont {Pollak},\ and\ \citenamefont {Cardona}}]{Laude1971}%
  \BibitemOpen
  \bibfield  {author} {\bibinfo {author} {\bibfnamefont {Lucien~D.}\
  \bibnamefont {Laude}}, \bibinfo {author} {\bibfnamefont {Fred~H.}\
  \bibnamefont {Pollak}}, \ and\ \bibinfo {author} {\bibfnamefont {Manuel}\
  \bibnamefont {Cardona}},\ }\bibfield  {title} {\enquote {\bibinfo {title}
  {Effects of uniaxial stress on the indirect exciton spectrum of silicon},}\
  }\href {\doibase 10.1103/physrevb.3.2623} {\bibfield  {journal} {\bibinfo
  {journal} {Physical Review B}\ }\textbf {\bibinfo {volume} {3}},\ \bibinfo
  {pages} {2623–2636} (\bibinfo {year} {1971})}\BibitemShut {NoStop}%
\bibitem [{\citenamefont {Kawakami}\ \emph {et~al.}(2014)\citenamefont
  {Kawakami}, \citenamefont {Scarlino}, \citenamefont {Ward}, \citenamefont
  {Braakman}, \citenamefont {Savage}, \citenamefont {Lagally}, \citenamefont
  {Friesen}, \citenamefont {Coppersmith}, \citenamefont {Eriksson},\ and\
  \citenamefont {Vandersypen}}]{Kawakami2014}%
  \BibitemOpen
  \bibfield  {author} {\bibinfo {author} {\bibfnamefont {E.}~\bibnamefont
  {Kawakami}}, \bibinfo {author} {\bibfnamefont {P.}~\bibnamefont {Scarlino}},
  \bibinfo {author} {\bibfnamefont {D.~R.}\ \bibnamefont {Ward}}, \bibinfo
  {author} {\bibfnamefont {F.~R.}\ \bibnamefont {Braakman}}, \bibinfo {author}
  {\bibfnamefont {D.~E.}\ \bibnamefont {Savage}}, \bibinfo {author}
  {\bibfnamefont {M.~G.}\ \bibnamefont {Lagally}}, \bibinfo {author}
  {\bibfnamefont {Mark}\ \bibnamefont {Friesen}}, \bibinfo {author}
  {\bibfnamefont {S.~N.}\ \bibnamefont {Coppersmith}}, \bibinfo {author}
  {\bibfnamefont {M.~A.}\ \bibnamefont {Eriksson}}, \ and\ \bibinfo {author}
  {\bibfnamefont {L.~M.~K.}\ \bibnamefont {Vandersypen}},\ }\bibfield  {title}
  {\enquote {\bibinfo {title} {Electrical control of a long-lived spin qubit in
  a si/sige quantum dot},}\ }\href {\doibase 10.1038/nnano.2014.153} {\bibfield
   {journal} {\bibinfo  {journal} {Nature Nanotechnology}\ }\textbf {\bibinfo
  {volume} {9}},\ \bibinfo {pages} {666–670} (\bibinfo {year}
  {2014})}\BibitemShut {NoStop}%
\bibitem [{\citenamefont {Yoneda}\ \emph {et~al.}(2018)\citenamefont {Yoneda},
  \citenamefont {Takeda}, \citenamefont {Otsuka}, \citenamefont {Nakajima},
  \citenamefont {Delbecq}, \citenamefont {Allison}, \citenamefont {Honda},
  \citenamefont {Kodera}, \citenamefont {Oda}, \citenamefont {Hoshi},
  \citenamefont {Usami}, \citenamefont {Itoh},\ and\ \citenamefont
  {Tarucha}}]{Yoneda2018}%
  \BibitemOpen
  \bibfield  {author} {\bibinfo {author} {\bibfnamefont {Jun}\ \bibnamefont
  {Yoneda}}, \bibinfo {author} {\bibfnamefont {Kenta}\ \bibnamefont {Takeda}},
  \bibinfo {author} {\bibfnamefont {Tomohiro}\ \bibnamefont {Otsuka}}, \bibinfo
  {author} {\bibfnamefont {Takashi}\ \bibnamefont {Nakajima}}, \bibinfo
  {author} {\bibfnamefont {Matthias~R.}\ \bibnamefont {Delbecq}}, \bibinfo
  {author} {\bibfnamefont {Giles}\ \bibnamefont {Allison}}, \bibinfo {author}
  {\bibfnamefont {Takafumi}\ \bibnamefont {Honda}}, \bibinfo {author}
  {\bibfnamefont {Tetsuo}\ \bibnamefont {Kodera}}, \bibinfo {author}
  {\bibfnamefont {Shunri}\ \bibnamefont {Oda}}, \bibinfo {author}
  {\bibfnamefont {Yusuke}\ \bibnamefont {Hoshi}}, \bibinfo {author}
  {\bibfnamefont {Noritaka}\ \bibnamefont {Usami}}, \bibinfo {author}
  {\bibfnamefont {Kohei~M.}\ \bibnamefont {Itoh}}, \ and\ \bibinfo {author}
  {\bibfnamefont {Seigo}\ \bibnamefont {Tarucha}},\ }\bibfield  {title}
  {\enquote {\bibinfo {title} {A \textgreater 99.9\%-fidelity quantum-dot spin
  qubit with coherence limited by charge noise},}\ }\href {\doibase
  10.1038/s41565-017-0014-x} {\bibfield  {journal} {\bibinfo  {journal} {Nature
  Nanotechnology}\ }\textbf {\bibinfo {volume} {13}},\ \bibinfo {pages}
  {102--106} (\bibinfo {year} {2018})}\BibitemShut {NoStop}%
\bibitem [{\citenamefont {Ferdous}\ \emph {et~al.}(2018)\citenamefont
  {Ferdous}, \citenamefont {Kawakami}, \citenamefont {Scarlino}, \citenamefont
  {Nowak}, \citenamefont {Ward}, \citenamefont {Savage}, \citenamefont
  {Lagally}, \citenamefont {Coppersmith}, \citenamefont {Friesen},
  \citenamefont {Eriksson}, \citenamefont {Vandersypen},\ and\ \citenamefont
  {Rahman}}]{Ferdous2018}%
  \BibitemOpen
  \bibfield  {author} {\bibinfo {author} {\bibfnamefont {Rifat}\ \bibnamefont
  {Ferdous}}, \bibinfo {author} {\bibfnamefont {Erika}\ \bibnamefont
  {Kawakami}}, \bibinfo {author} {\bibfnamefont {Pasquale}\ \bibnamefont
  {Scarlino}}, \bibinfo {author} {\bibfnamefont {Michał~P.}\ \bibnamefont
  {Nowak}}, \bibinfo {author} {\bibfnamefont {D.~R.}\ \bibnamefont {Ward}},
  \bibinfo {author} {\bibfnamefont {D.~E.}\ \bibnamefont {Savage}}, \bibinfo
  {author} {\bibfnamefont {M.~G.}\ \bibnamefont {Lagally}}, \bibinfo {author}
  {\bibfnamefont {S.~N.}\ \bibnamefont {Coppersmith}}, \bibinfo {author}
  {\bibfnamefont {Mark}\ \bibnamefont {Friesen}}, \bibinfo {author}
  {\bibfnamefont {Mark~A.}\ \bibnamefont {Eriksson}}, \bibinfo {author}
  {\bibfnamefont {Lieven M.~K.}\ \bibnamefont {Vandersypen}}, \ and\ \bibinfo
  {author} {\bibfnamefont {Rajib}\ \bibnamefont {Rahman}},\ }\bibfield  {title}
  {\enquote {\bibinfo {title} {Valley dependent anisotropic spin splitting in
  silicon quantum dots},}\ }\href {\doibase 10.1038/s41534-018-0075-1}
  {\bibfield  {journal} {\bibinfo  {journal} {npj Quantum Information}\
  }\textbf {\bibinfo {volume} {4}} (\bibinfo {year} {2018}),\
  10.1038/s41534-018-0075-1}\BibitemShut {NoStop}%
\bibitem [{\citenamefont {Gradwohl}\ \emph {et~al.}(2025)\citenamefont
  {Gradwohl}, \citenamefont {Cvitkovich}, \citenamefont {Lu}, \citenamefont
  {Koelling}, \citenamefont {Oezkent}, \citenamefont {Liu}, \citenamefont
  {Waldh\"{o}r}, \citenamefont {Grasser}, \citenamefont {Niquet}, \citenamefont
  {Albrecht}, \citenamefont {Richter}, \citenamefont {Moutanabbir},\ and\
  \citenamefont {Martin}}]{Gradwohl2025}%
  \BibitemOpen
  \bibfield  {author} {\bibinfo {author} {\bibfnamefont {Kevin-P.}\
  \bibnamefont {Gradwohl}}, \bibinfo {author} {\bibfnamefont {Lukas}\
  \bibnamefont {Cvitkovich}}, \bibinfo {author} {\bibfnamefont {Chen-Hsun}\
  \bibnamefont {Lu}}, \bibinfo {author} {\bibfnamefont {Sebastian}\
  \bibnamefont {Koelling}}, \bibinfo {author} {\bibfnamefont {Maximilian}\
  \bibnamefont {Oezkent}}, \bibinfo {author} {\bibfnamefont {Yujia}\
  \bibnamefont {Liu}}, \bibinfo {author} {\bibfnamefont {Dominic}\ \bibnamefont
  {Waldh\"{o}r}}, \bibinfo {author} {\bibfnamefont {Tibor}\ \bibnamefont
  {Grasser}}, \bibinfo {author} {\bibfnamefont {Yann-Michel}\ \bibnamefont
  {Niquet}}, \bibinfo {author} {\bibfnamefont {Martin}\ \bibnamefont
  {Albrecht}}, \bibinfo {author} {\bibfnamefont {Carsten}\ \bibnamefont
  {Richter}}, \bibinfo {author} {\bibfnamefont {Oussama}\ \bibnamefont
  {Moutanabbir}}, \ and\ \bibinfo {author} {\bibfnamefont {Jens}\ \bibnamefont
  {Martin}},\ }\bibfield  {title} {\enquote {\bibinfo {title} {Enhanced
  nanoscale ge concentration oscillations in si/sige quantum well through
  controlled segregation},}\ }\href {\doibase 10.1021/acs.nanolett.4c05326}
  {\bibfield  {journal} {\bibinfo  {journal} {Nano Letters}\ }\textbf {\bibinfo
  {volume} {25}},\ \bibinfo {pages} {4204–4210} (\bibinfo {year}
  {2025})}\BibitemShut {NoStop}%
\bibitem [{\citenamefont {Paquelet~Wuetz}\ \emph {et~al.}(2022)\citenamefont
  {Paquelet~Wuetz}, \citenamefont {Losert}, \citenamefont {Koelling},
  \citenamefont {Stehouwer}, \citenamefont {Zwerver}, \citenamefont {Philips},
  \citenamefont {Madzik}, \citenamefont {Xue}, \citenamefont {Zheng},
  \citenamefont {Lodari}, \citenamefont {Amitonov}, \citenamefont
  {Samkharadze}, \citenamefont {Sammak}, \citenamefont {Vandersypen},
  \citenamefont {Rahman}, \citenamefont {Coppersmith}, \citenamefont
  {Moutanabbir}, \citenamefont {Friesen},\ and\ \citenamefont
  {Scappucci}}]{paquelet_wuetz_atomic_2022}%
  \BibitemOpen
  \bibfield  {author} {\bibinfo {author} {\bibfnamefont {Brian}\ \bibnamefont
  {Paquelet~Wuetz}}, \bibinfo {author} {\bibfnamefont {Merritt~P.}\
  \bibnamefont {Losert}}, \bibinfo {author} {\bibfnamefont {Sebastian}\
  \bibnamefont {Koelling}}, \bibinfo {author} {\bibfnamefont {Lucas E.~A.}\
  \bibnamefont {Stehouwer}}, \bibinfo {author} {\bibfnamefont {Anne-Marije~J.}\
  \bibnamefont {Zwerver}}, \bibinfo {author} {\bibfnamefont {Stephan G.~J.}\
  \bibnamefont {Philips}}, \bibinfo {author} {\bibfnamefont {Mateusz~T.}\
  \bibnamefont {Madzik}}, \bibinfo {author} {\bibfnamefont {Xiao}\ \bibnamefont
  {Xue}}, \bibinfo {author} {\bibfnamefont {Guoji}\ \bibnamefont {Zheng}},
  \bibinfo {author} {\bibfnamefont {Mario}\ \bibnamefont {Lodari}}, \bibinfo
  {author} {\bibfnamefont {Sergey~V.}\ \bibnamefont {Amitonov}}, \bibinfo
  {author} {\bibfnamefont {Nodar}\ \bibnamefont {Samkharadze}}, \bibinfo
  {author} {\bibfnamefont {Amir}\ \bibnamefont {Sammak}}, \bibinfo {author}
  {\bibfnamefont {Lieven M.~K.}\ \bibnamefont {Vandersypen}}, \bibinfo {author}
  {\bibfnamefont {Rajib}\ \bibnamefont {Rahman}}, \bibinfo {author}
  {\bibfnamefont {Susan~N.}\ \bibnamefont {Coppersmith}}, \bibinfo {author}
  {\bibfnamefont {Oussama}\ \bibnamefont {Moutanabbir}}, \bibinfo {author}
  {\bibfnamefont {Mark}\ \bibnamefont {Friesen}}, \ and\ \bibinfo {author}
  {\bibfnamefont {Giordano}\ \bibnamefont {Scappucci}},\ }\bibfield  {title}
  {\enquote {\bibinfo {title} {Atomic fluctuations lifting the energy
  degeneracy in {Si}/{SiGe} quantum dots},}\ }\href {\doibase
  10.1038/s41467-022-35458-0} {\bibfield  {journal} {\bibinfo  {journal}
  {Nature Communications}\ }\textbf {\bibinfo {volume} {13}},\ \bibinfo {pages}
  {7730} (\bibinfo {year} {2022})}\BibitemShut {NoStop}%
\end{thebibliography}%

\end{document}